\documentclass[prb,twocolumn,showpacs,amsmath,amssymb,superscriptaddress,floatfix,reprint,nofootinbib]{revtex4-2}
\usepackage{amssymb}
\usepackage{amsbsy}
\usepackage{amsmath}
\usepackage{mathtools}
\usepackage{mathrsfs}
\usepackage{epsfig}
\usepackage{graphicx}
\usepackage{array}
\usepackage{textcomp}
\usepackage{xcolor}
\usepackage{braket}
\usepackage{hhline}
\usepackage{dcolumn}
\usepackage{dsfont}
\usepackage{comment}
\usepackage{bm}

\makeatletter 
    
\renewcommand\onecolumngrid{% <<<<<<
\do@columngrid{one}{\@ne}%
\def\set@footnotewidth{\onecolumngrid}% <<<<<<<<<<<<<<<<
\def\footnoterule{\kern-6pt\hrule width 1.5in\kern6pt}%
}
\usepackage{hyperref}
\hypersetup{
	pdffitwindow=false,            % window fit to page
	pdfstartview={Fit},            % fits width of page to window
	colorlinks=true,               % coloured links, not boxed
	linkcolor=blue,      % colour of internal links
	citecolor=blue,       % colour of links to bibliography
	urlcolor=blue           % colour of external links
}
\usepackage[final]{showkeys}
\usepackage[justification=raggedright,font=small]{caption}
\usepackage[titletoc,toc,title]{appendix}
\usepackage[normalem]{ulem}
\usepackage{lineno}
\usepackage[dvipsnames]{xcolor}
\usepackage{tcolorbox}
\usepackage{algpseudocode}
\usepackage{algorithm}
\usepackage{lipsum}
\newcommand{\prlsec}[1]{\emph{\textcolor{blue}{#1}} ---}

\newcommand{\tr}{\text{Tr}}
\newcommand{\eq}[1]{\begin{equation} #1 \end{equation}}
\newcommand{\eqsp}[1]{\begin{split} #1 \end{split}}
\newcommand{\sket}{\rangle \rangle }
\newcommand{\sbra}{\langle \langle}

\newcommand{\s}[1]{\hat{\hat{#1}}}
\newcommand{\tdgamma}{\widetilde{\gamma}}
\begin{document}

\title{Topology in the Floquet Quantum Ising Channel}

\author{Sanket Chirame}
\email{schirame@bard.edu}
\affiliation{Physics Program, Bard College, 30 Campus Road, Annandale-on-Hudson, New York 12504, USA}

\author{Aditi Mitra}
\affiliation{Center for Quantum Phenomena, Department of Physics, New York University, 726 Broadway, New York, New York 10003, USA}

\author{Abhinav Prem}
\affiliation{Physics Program, Bard College, 30 Campus Road, Annandale-on-Hudson, New York 12504, USA}

\date{\today}

\begin{abstract}
We introduce the Floquet quantum Ising channel, a kicked Ising circuit with dephasing after each gate, and establish a bulk-boundary correspondence for its relaxation dynamics. While the channel is interacting, its single-Majorana sector remains analytically tractable. Below complete dephasing, the bulk winding numbers of the unitary circuit are unchanged, while all edge modes decay as the system relaxes to a featureless steady state, with edge autocorrelations outlasting those in the bulk. In contrast to the unitary circuit where an edge mode at $0$ or $\pi$ is topological unless parameters are fine-tuned, in the channel, accidental pairs of edge modes locked at $0$ or $\pi$ persist over extended regions of the trivial phase. Time reversal of the channel induces a chiral symmetry in the single-Majorana sector, which we use to assign a charge to each such mode. At a given edge, the net charge in each gap is fixed by the corresponding bulk winding number, whereas accidental pairs carry opposite charges and disappear at an exceptional point without closing the bulk gap.
\end{abstract}

\maketitle

%%%%%%%%%%%%%%%%%%%%%%%%%%%%%%%%%%%%%%%%%%
%%%%%%%%%%%%%%%%%%%%%%%%%%%%%%%%%%%%%%%%%%

\begin{figure}[t]
\centering
	\includegraphics[width=\columnwidth]{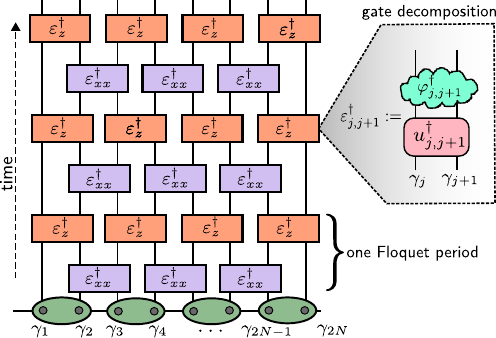}     
    \caption{Schematic brickwork circuit of the Floquet quantum Ising channel in the Majorana representation (see Eq.~\eqref{eq:channel-composition}) for OBC in the Heisenberg picture. One period of $\mathcal{E}^\dagger$ comprises two layers of channel-gates acting on nearest-neighbor Majorana operators. The inset shows the decomposition of the local gates into a unitary gate $u^\dagger$ (Eq.~\eqref{eq:udag-gate}) followed by a dephasing channel $\varphi^\dagger$ (Eq.~\eqref{eq:phidag-gate} ). Purple (orange) gates are parameterized by $\theta_{xx},p_{xx}$ ($\theta_z,p_z$). This two-layer operator repeats with period $T$. With PBC, an additional gate acts on $\gamma_1$ and $\gamma_{2N}$ in every purple layer.} 
    \label{fig:setup} 
\end{figure}

%%%%%%%%%%%%%%%%%%%%%%%%%%%%%%%%%%%%%%%%%%
%%%%%%%%%%%%%%%%%%%%%%%%%%%%%%%%%%%%%%%%%%

\prlsec{Introduction}
Driven quantum systems realize nonequilibrium phases with no static counterpart~\cite{khemani2016PhaseStructureDriven,royHarper2017floquetClassification,harper2020TopologyBrokenSymmetry}. In the driven Ising chain, which maps to a chain of Majorana fermions, the drive can bind Majorana $\pi$ modes to the edges alongside the zero modes of the static Kitaev chain~\cite{kitaev2001UnpairedMajoranaFermions}, so that the edge spin oscillates at twice the drive period~\cite{jiang2011MajoranaFermionsEquilibrium,thakurathi2013FloquetGenerationMajorana,khemani2016PhaseStructureDriven}. These phases are stable to symmetric perturbations for free fermions~\cite{asboth2013BulkboundaryCorrespondenceChiral,asboth2014ChiralSymmetryBulkboundary} and in many-body localized chains~\cite{khemani2016PhaseStructureDriven,elseNayak2016timeCrystal,vonkeyserlingk2016AbsoluteStabilitySpatiotemporal}; in clean interacting chains, the edge modes become almost strong modes with long but finite lifetimes~\cite{kemp2017LongCoherenceTimes,else2017PrethermalStrongZero,yatesMitra2019almostSZMfloquet,yates2020LifetimeAlmostStrong,yeh2023DecayRatesAlmostSZM}. On superconducting processors, where such phases have been realized~\cite{mi2022time,zhang2022digital,mi2022noise}, the period-doubled edge signal decays with lifetimes comparable to single-qubit relaxation times~\cite{mi2022noise}. On a noisy device, the drive is a Floquet quantum channel, i.e., a quantum channel applied periodically, and noise such as dephasing typically drives the system towards a featureless steady state. Topology must then appear in the relaxation dynamics, raising the question of whether the phase diagram of the driven Ising chain retains a sharp meaning once its gates are noisy, and if so, what the decay of a boundary spin reveals about the bulk.

Much of what is known about topology away from unitary dynamics concerns non-Hermitian Hamiltonians or non-unitary evolution operators~\cite{gong2018TopologicalPhasesNonHermitian,kawabata2019SymmetryTopology38fold}, including chiral-symmetric non-unitaries with $0$ and $\pi$ edge modes~\cite{mochizuki2020non,liu2022sym,zhou2020NonHermitianFloquetTopological,zhou2023nonhermitianTopologyReview}. These typically describe postselected dynamics~\cite{chaduteau2026postselectedComparison} and, already at the single-particle level, keeping the quantum jumps can change spectral topology~\cite{kochBudich2026LiouvillianTopologyNonreciprocal}. In the free setting, driven-dissipative chains can host $0$ and $\pi$ edge modes~\cite{caspel2019DrivenDissipativeKitaevChain,gogoi2026DissipationinducedMajarona}. Dephasing, ubiquitous in quantum devices, is outside this paradigm as it induces  interactions~\cite{medvedyeva2016ExactBetheAnsatz,shibata2019dissipativeIsing,barthel2022solvingQuasiFree}. In static chains, dephasing can generate a point-gap winding and a skin effect~\cite{chaduteau2026TopologyDecoherence} or Liouville-Majorana modes~\cite{xu2023LiouvilleMajorana}. This raises the broader question of how dephasing influences topology in periodically driven many-body systems.

In this Letter, we address this question in the Floquet quantum Ising channel, in which each transverse-field or Ising gate is followed by dephasing in its eigenbasis. Although the channel is interacting and higher-order correlations violate Wick's theorem, the equations of motion for single Majorana operators close~\cite{zunkovic2014ClosedHierarchyCorrelations,barthel2022solvingQuasiFree,pocklington2026insights}, so this sector can be solved analytically. In the bulk, each layer damps all Majoranas uniformly, and the winding numbers labeling the trivial, $0$, $\pi$, and $0$--$\pi$ phases of the Floquet Ising chain keep their unitary values below complete dephasing. At an edge, they govern decaying modes whose eigenvalues are pinned to the positive or negative real axis. Such modes outlast the bulk when the Ising gates are noisy but, unlike in the unitary chain, they also occur accidentally over extended regions of the trivial phase, so a long-lived edge mode does not by itself signal topology \cite{gogoi2026DissipationinducedMajarona}. To separate the two cases, we assign a chiral charge $\pm 1$ to each edge mode with a real eigenvalue, using a chiral symmetry inherited from time reversal of the many-body channel together with Hermiticity preservation~\cite{lieuCooper2020TenfoldWayLindblad,altland2021symmetryClassFermionic,kawabata2023sym,sa2023sym}. Accidental modes at the same edge carry opposite charges and can leave the real axis in pairs without closing the bulk gap, whereas the net charge at the left edge, evaluated separately in the $0$ and $\pi$ gaps, equals the corresponding bulk winding number.

%%%%%%%%%%%%%%%%%%%%%%%%%%%%%%%%%%%%%%%%%%
%%%%%%%%%%%%%%%%%%%%%%%%%%%%%%%%%%%%%%%%%%

\prlsec{Model} We consider a chain of $N$ qubits driven by a noisy kicked transverse-field Ising circuit. Each period evolves the mixed state $\rho$ by applying a layer of transverse-field rotations $e^{i \theta_z Z_j/2}$ followed by a layer of Ising rotations $e^{i \theta_{xx}X_j X_{j+1}/2}$. Without noise, this is the Floquet Ising chain~\cite{khemani2016PhaseStructureDriven,thakurathi2013FloquetGenerationMajorana}, whereas here, each gate is followed by dephasing in its own eigenbasis: a $Z_j$ error with probability $p_z$ after each field rotation and an $X_j X_{j+1}$ error with probability $p_{xx}$ after each Ising rotation. Order is irrelevant since each error commutes with its corresponding gate.

The Jordan-Wigner transformation $Z_j = -i \gamma_{2j-1} \gamma_{2j}$, $X_j = \big( \prod_{\ell < j} Z_\ell \big) \gamma_{2j-1}$ maps this onto $2N$ Majorana operators obeying canonical anti-commutation relations $\{\gamma_j, \gamma_k \} = 2\delta_{jk}$. Both gates remain local, and each acts on a neighboring pair of Majoranas (Fig.~\ref{fig:setup}). Each elementary gate $\varepsilon^\dagger_{j,j+1} = \varphi^\dagger_{j,j+1} \ u^\dagger_{j,j+1}$ is a composition of a unitary gate, with action
\eq{\label{eq:udag-gate}u^\dagger_{j,j+1}[\hat{O}] = e^{\frac{-\theta_j}{2}\gamma_{j}\gamma_{j+1}} \hat{O} e^{\frac{\theta_j}{2}\gamma_{j}\gamma_{j+1}},} 
in the Heisenberg picture, followed by dephasing, 
\eq{\label{eq:phidag-gate}\varphi^\dagger_{j,j+1}[\hat{O}] = (1-p_j)\hat{O} + p_j\gamma_j\gamma_{j+1} \hat{O} \gamma_{j+1}\gamma_j.}
Here, $\theta_{2j}=\theta_{xx}$, $\theta_{2j+1}=\theta_z$, and we set $p_{2j}=p_{xx}$ and $p_{2j+1}=p_z$. The one-period evolution is given by the brickwork composition
\eq{\label{eq:channel-composition}\hat{O}(T) =\left(\prod_{j=1}^N {\varepsilon^\dagger_{2j-1,2j}}\right) \ \left( \prod_{j=1}^{N-1} {\varepsilon^\dagger_{2j,2j+1}} \right) [\hat{O}]:=\mathcal{E}^\dagger[\hat{O}].}
With open boundary conditions (OBC), $\mathcal{E^\dagger}$ is exactly the spin circuit described above; with periodic boundary conditions (PBC) ($\gamma_{2N+1}\equiv \gamma_1$), the Majorana channel differs from the spin channel by a global parity string (see Supplemental Material (SM)~\cite{SM} for details).

Besides discrete time translation symmetry, this model has two properties that dynamically decouple sectors of operator space. First, the channel is strongly symmetric under a $\mathbb{Z}_2$ symmetry generated by $\hat{P} = \prod_{j=1}^N(-i\gamma_{2j-1}\gamma_{2j})$, enforcing conservation of fermion number-parity.
Consequently, $\mathcal{E}^\dagger$ has at least two fixed points, $\mathbb{I}$ and $\hat{P}$~\cite{buca2012NoteSymmetryReductions,albert2014SymmetriesConservedQuantities}. For $p_z,p_{xx}>0$ it has no other fixed points~\cite{SM}, so an initial state of parity $\pm 1$ relaxes to $2^{-N}(\mathbb{I}\pm\hat{P})$, the maximally mixed state of that parity sector. Second, each gate maps single Majorana operators only onto linear combinations of single Majorana operators, 
\eq{\label{eq:single-particle}\eqsp{\varepsilon^\dagger_{j,j+1}[\gamma_{j}] &= r_j\left(\cos{\theta_j}\gamma_{j} +\sin{\theta_j}\gamma_{j +1}\right),\\
\varepsilon^\dagger_{j,j+1}[\gamma_{j+1}] &= r_j\left(\cos{\theta_j}\gamma_{j+1} -\sin{\theta_j}\gamma_{j }\right),}}
with $r_j=1-2 p_j$. In general, no gate changes the number of Majorana operators in an operator string, so $\mathcal{E}^\dagger$ is block-diagonal in this number $0, 1,\dots, 2N$~\cite{prosen2008third} and the equations of motion for $n$-point correlators close~\cite{zunkovic2014ClosedHierarchyCorrelations,barthel2022solvingQuasiFree}. In the SM~\cite{SM}, we show that every fermion-parity-conserving channel built from gates on nearest-neighbor pairs of Majoranas acts on operators as Eqs.~(\ref{eq:udag-gate})--(\ref{eq:phidag-gate}) for suitable $\theta_j,p_j$: conservation of operator size is thus a generic property of this family of channels. Below, we focus on the single-particle block $n=1$, which determines autocorrelations of the edge spin $X_1 = \gamma_1$ exactly.

%%%%%%%%%%%%%%%%%%%%%%%%%%%%%%%%%%%%%%%%%%
\begin{figure}[t]
\centering
    \includegraphics[]{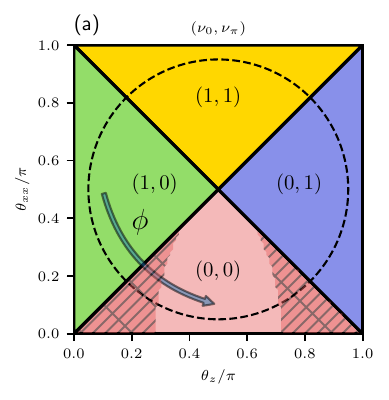}
	\includegraphics[width=\columnwidth]{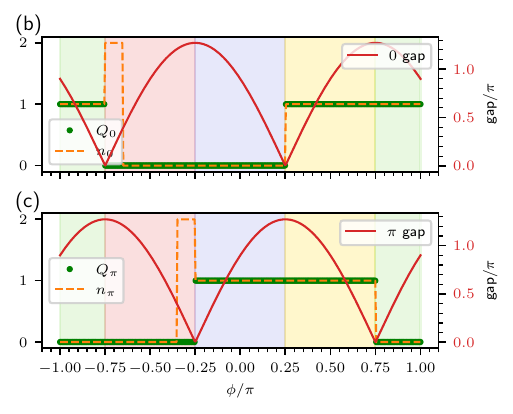}    
    \caption{(a) Bulk phase diagram of the single-Majorana sector in the $(\theta_{z},\theta_{xx})$ plane, valid for any $0<r_{xx},r_z\le1$. Phases are labeled by the winding numbers $(\nu_0,\nu_\pi)$ of Eq.~\eqref{eq:winding-result}. Hatching marks the part of the trivial phase with accidental edge modes, shown for $r_{xx}=0.12$. (b,c) Bulk-boundary correspondence along the dashed circle in (a): the $0$ and $\pi$ gaps, the net charges $Q_{0,\pi}$ [Eq.~\eqref{eq:main-charge}], and the number $n_{0,\pi}$ of real edge modes are plotted as a function of the angular parameter $\phi$. \newline The $0$ and $\pi$ gaps are respectively defined as $2\min(|\arg\lambda|)$ and $2\max(|\arg\lambda|)$, where $\arg\lambda\in(-\pi,\pi]$ (y-axis scale on the right side). 
    $Q_{0,\pi}$ changes only where the corresponding gap closes, whereas $n_{0,\pi}$ also changes inside the trivial phase (shown on y-axis scale on the left side). Edge modes are those at the left end of a semi-infinite chain with $r_z=0.9$, $r_{xx}=0.12$~\cite{SM}.}\label{fig:bulk-boundary}
\end{figure}
%%%%%%%%%%%%%%%%%%%%%%%%%%%%%%%%%%%%%%%%%%

\begin{figure*}
    \centering
    \includegraphics[width=\textwidth]{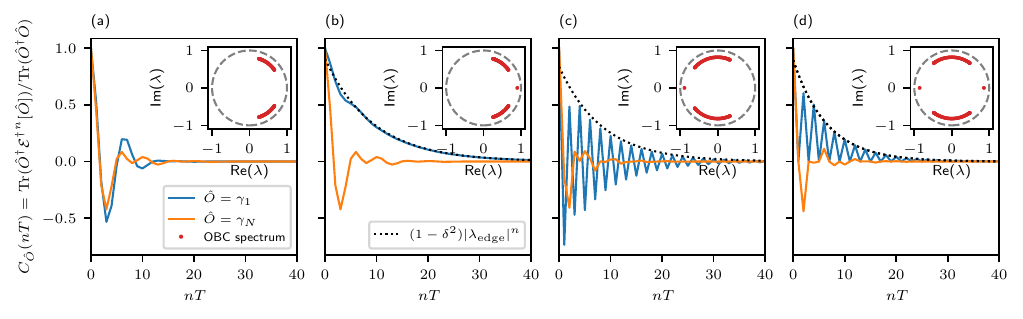}
    \caption{Autocorrelation $C_{\hat{O}}(nT)$ of the edge operator $\hat{O}=\gamma_1$ (blue) and the bulk operator $\hat{O}=\gamma_{N}$ (orange) at stroboscopic times, for $2N=200$ Majoranas with open boundaries and $r_{z}=0.91$, $r_{xx}=0.9$. The angles $(\theta_z,\theta_{xx})$ place each panel in (a) the trivial phase, $(0.3\pi,0.1\pi)$, with no edge mode; (b) the $0$ phase, $(0.1\pi,0.3\pi)$, with one real positive edge eigenvalue; (c) the $\pi$ phase, $(0.8\pi,0.43\pi)$, with one real negative edge eigenvalue and a period-doubled signal; (d) the $0$--$\pi$ phase, $(0.5\pi,0.8\pi)$, with both. Black dotted lines: analytic prediction from the edge-mode solution~\cite{SM}. Insets: open-boundary spectrum in the complex plane.}\label{fig:obc-autocorr}
\end{figure*}

%%%%%%%%%%%%%%%%%%%%%%%%%%%%%%%%%%%%%%%%%%
\prlsec{Single-Particle Topology} We define the single-particle channel as the $2N \times 2N$ matrix $\Sigma^\dagger$ with $\mathcal{E}^\dagger [\gamma_j] = \sum_i \Sigma_{ij}^\dagger \gamma_i$, that is, $\Sigma_{ij}^\dagger = \tr \left(\gamma_i \mathcal{E}^\dagger [\gamma_j] \right)/2^N$, and seek its topologically distinct phases. Two antiunitary symmetries of the many-body channel constrain it. The first holds for every channel: Hermiticity preservation, $\mathcal{E}^\dagger [\hat{O}^\dagger] = (\mathcal{E}^\dagger [\hat{O}])^\dagger$ for any $\hat{O}$, or $\mathcal{J} \mathcal{E}^\dagger \mathcal{J} = \mathcal{E}^\dagger$ with $\mathcal{J}[\hat{O}]=\hat{O}^\dagger$ (modular conjugation). Since the $\gamma_j$ are Hermitian, $\Sigma$ is a real matrix, $\Sigma=\Sigma^*$, and its eigenvalues $\lambda$ are real or come in complex-conjugate pairs.

The second is time reversal, which requires a symmetric time frame. Shifting the reference time to the middle of the Ising layer~\cite{asboth2014ChiralSymmetryBulkboundary,royHarper2017floquetClassification}, we define $\mathcal{E}^\dagger_C := \sqrt{\mathcal{E}_{xx}^\dagger} \mathcal{E}_z^\dagger\sqrt{\mathcal{E}_{xx}^\dagger}$, where $\sqrt{\mathcal{E}_{xx}^\dagger}$ is of the form Eqs.~\eqref{eq:udag-gate}--\eqref{eq:phidag-gate} with $\theta_{xx} \to \theta_{xx}/2$ and $r_{xx} \to \sqrt{r_{xx}}$~\cite{SM}. This channel has the same spectrum as $\mathcal{E}^\dagger$ and obeys $\mathcal{K}\mathcal{E}^\dagger_C\mathcal{K}=\mathcal{E}_C$, where $\mathcal{K}$ is complex conjugation in the $Z$ basis, $\mathcal{K}[\gamma_{j}] = (-1)^{j+1}\gamma_{j}$.\footnote{At $p_z = p_{xx} = 0$, this reduces to $\mathcal{K} U_C \mathcal{K} = U_C^\dagger$, the time-reversal symmetry of the Floquet Ising unitary at its symmetric point. With noise, this is equivalent to quantum detailed balance with respect to the infinite temperature state (see Refs.~\cite{agarwal1973,carmichael1976,roberts2021}).} On single Majoranas, $\mathcal{K}$ acts as the diagonal matrix $\Gamma_{ij} = (-1)^{j+1} \delta_{ij}$ followed by complex conjugation of the coefficients, which gives $\Gamma \Sigma_C^T \Gamma = \Sigma_C$. Since $\Sigma_C$ is also real, the two conditions combine into a chiral symmetry,
\eq{\label{eq:chiral-condition}\Gamma \Sigma_C \Gamma  = \Sigma_C^\dagger.}

Reality and the transpose condition are the PHS$^\dagger$ and TRS$^\dagger$ conditions of Ref.~\cite{kawabata2019SymmetryTopology38fold}, which place this family of channels in class BDI$^\dagger$ and, combined, give the chiral symmetry condition Eq.~\eqref{eq:chiral-condition}. Since these symmetries pair $\lambda$ with $\lambda^*$, an isolated real eigenvalue cannot leave the real axis by itself. Following Ref.~\cite{liu2022sym}, we define ``angle" gaps: $\Sigma_C$ has a $0$ ($\pi$) gap if no eigenvalue has $\arg \lambda = 0 \, (\pi)$. These gaps are thus symmetry protected and allow us to identify the topologically distinct phases of our model.

We compute bulk topological invariants via the half-period map $F^\dagger=\sqrt{\Sigma_z^\dagger}\sqrt{\Sigma^\dagger_{xx}}$~\cite{cardosoMitra2025gaplessTopology,verresen2018TopologyEdgeModes}. Fourier transforming Eq.~\eqref{eq:single-particle} gives~\cite{SM}
\eq{\label{eq:main-ff}F^\dagger(k) = \sqrt{r_{xx}r_{z}}\begin{pmatrix}
    \zeta(k) & -\eta^*(k)\\
    \eta(k) & \zeta^*(k)
\end{pmatrix},}
where the $2 \times 2$ matrix acts on the sublattice space, with $\eta(k) = \cos{\frac{\theta_{xx}}{2}}\sin{\frac{\theta_{z}}{2}}-e^{ik}\sin{\frac{\theta_{xx}}{2}}\cos{\frac{\theta_{z}}{2}}$ and $\zeta(k) = \cos{\frac{\theta_{xx}}{2}}\cos{\frac{\theta_{z}}{2}}+e^{ik}\sin{\frac{\theta_{xx}}{2}}\sin{\frac{\theta_{z}}{2}}$. Thus, noise enters only through the prefactor. The $0$ ($\pi$) gap of $\Sigma^\dagger_C$ is open as long as $\eta(k)$ ($\zeta(k)$) does not vanish for any $k$. The integer winding numbers are defined as $\nu_0 = \frac{1}{2\pi }\int d \arg{(\eta)}, \ \nu_\pi = \frac{1}{2\pi }\int d \arg{(\zeta)}$~\cite{cardosoMitra2025gaplessTopology}, and evaluate to~\cite{SM}
\eq{\label{eq:winding-result}\nu_0 = \begin{cases}
    0 , \ &\text{if} \ \theta_{xx}<\theta_{z} \\
    1 , \ &\text{if} \ \theta_{xx}>\theta_{z}
\end{cases}, \quad \nu_\pi = \begin{cases}
    0 , \ &\text{if} \ \theta_{xx}<\pi-\theta_{z} \\
    1 , \ &\text{if} \ \theta_{xx}>\pi-\theta_{z}
\end{cases}}
for $\theta_{xx},\theta_{z}\in[0,\pi]$. As in the unitary chain, $(\nu_{0},\nu_\pi)$ labels the trivial, $0$, $\pi$, and $0$-$\pi$ phases (see Fig.~\ref{fig:bulk-boundary}(a)). Since these are independent of $r_{xx},r_{z}\neq 0$, the phase diagram is inherited from that of the unitary chain; in other words, the four phases are robust against finite noise.

\prlsec{Bulk-boundary correspondence} The inset of Fig.~\ref{fig:obc-autocorr} shows the eigenvalue spectrum of our model with OBC. Non-zero bulk winding numbers ($\nu_{0},\nu_{\pi}$) accompany localized edge modes whose eigenvalues lie inside the zero or $\pi$ gaps. We construct these modes analytically in the SM~\cite{SM}. Edge modes with real eigenvalues also appear in parts of the trivial phase (hatched region in Fig.~\ref{fig:bulk-boundary}(a)), in pairs within the same bulk gap. Such pairs persist over extended regions of parameter space, whereas in the unitary circuit an accidental pair at quasienergy $0$ or $\pi$ occurs only on fine-tuned lines; we return to the reason below.
Hence, the number $n_{0,\pi}$ of real edge modes does not track the bulk topological invariant (see Fig.~\ref{fig:bulk-boundary}(b,c)). We now show that a chiral charge sharply distinguishes the two cases: the topologically protected edge modes cannot be removed from the real axis without closing the bulk gap or breaking the chiral symmetry, while the accidental pairs can.

The edge modes are eigenvectors of a non-normal matrix. With OBC, the edge Majoranas $\gamma_1$ and $\gamma_{2N}$ are not acted on by the Ising layer and thus escape the corresponding dephasing gate. Due to this, $\Sigma_C$ is non-normal whenever $r_{xx}<1$ (the accidental modes likewise require $r_{xx} < 1$~\cite{SM}). Its left and right eigenvectors, defined by $\Sigma_C^\dagger l_\lambda=\lambda^* l_\lambda$ and $\Sigma_C r_\lambda=\lambda r_\lambda$, therefore do not coincide, and are normalized through the biorthogonality relation $l^\dagger_{\lambda'}r_\lambda=\delta_{\lambda\lambda'}$~\cite{ashidaUeda2020NonHermitianReview}. Chirality (Eq.~\eqref{eq:chiral-condition}) implies that $\Sigma_C$ is self-adjoint with respect to the indefinite metric $\Gamma$~\cite{melkani2023DegeneraciesSymmetryBreaking}. Since $\Sigma_C\Gamma l_\lambda=\lambda^*\Gamma l_\lambda$, the vector $\Gamma l_\lambda$ is a right eigenvector with eigenvalue $\lambda^*$, and biorthogonality gives $l_\lambda^\dagger\Gamma l_\lambda=0$ whenever $\lambda$ is complex. For a non-degenerate real eigenvalue, $l_\lambda^\dagger\Gamma l_\lambda$ is instead nonzero, and its sign (also known as the Krein signature) cannot change while the eigenvalue stays non-degenerate. A real eigenvalue can therefore leave the real axis only by meeting one of opposite sign (generically at an exceptional point~\cite{melkani2023DegeneraciesSymmetryBreaking}), after which the two continue as a complex-conjugate pair.

We thus define the net chiral charge of $0$ or $\pi$ modes at one end of a semi-infinite system as
\eq{\label{eq:main-charge}Q_{0} = \sum_{\lambda_j>0}\operatorname{sgn}\bigl(l_j^\dagger \Gamma l_j\bigr), \qquad Q_{\pi} = \sum_{\lambda_j<0}\operatorname{sgn}\bigl(l_j^\dagger \Gamma l_j\bigr),}
where the sums run over the real eigenvalues $\lambda_j$ of modes localized at the left end. Each summand, the Krein signature of $\lambda_j$~\cite{melkani2023DegeneraciesSymmetryBreaking}, is the charge of that mode; at the right end, every charge is reversed.
Since $\Sigma_C$ is invertible for $r_{xx},r_z>0$, a real eigenvalue cannot cross the origin. In particular, it can leave the real axis only with a partner of opposite signature, and it can merge with the bulk only where the bulk gap closes. Thus the charges are invariant under local deformations that preserve chiral symmetry (Eq.~\eqref{eq:chiral-condition}) and keep the corresponding bulk gap open. In the unitary limit, each edge mode lives on a single sublattice $A$ (odd Majoranas) or $B$ (even Majoranas), so that $l^\dagger\Gamma l=\pm1$ for a normalized mode and $Q_{0,\pi}$ reduces to the usual count of $A$- minus $B$-sublattice modes in the corresponding gap~\cite{asboth2014ChiralSymmetryBulkboundary}. With noise, the modes spread over both sublattices~\cite{SM} and $l^\dagger\Gamma l$ is no longer $\pm1$, but its sign remains well defined. At the left end we find $(Q_0,Q_\pi)=(\nu_0,\nu_\pi)$ throughout the phase diagram (see Fig.~\ref{fig:bulk-boundary}(b,c) and the SM~\cite{SM}). The two modes of an accidental pair, by contrast, have opposite charges and contribute zero to $Q_{0,\pi}$. Because their eigenvalues have different moduli, a chiral-symmetric coupling between them must exceed a finite threshold before the eigenvalues coalesce at an exceptional point~\cite{SM,melkani2023DegeneraciesSymmetryBreaking} and leave the real axis, which happens without closing the bulk gap. In the unitary circuit, both moduli equal one, the threshold vanishes, and any such coupling splits the pair at once.

Time reversal is what makes the edge invariant an integer and not merely a parity. Hermiticity preservation, which holds for every channel, makes $\Sigma$ real. The eigenvalues of a real matrix are real or come in conjugate pairs, so a single real edge eigenvalue cannot become complex by itself, and since $\Sigma$ is invertible, it cannot cross the origin from one half-axis to the other. Two real eigenvalues in the same gap at the same end, however, can meet and leave the real axis as a conjugate pair. Without time reversal, therefore, only the parity of $n_{0,\pi}$ is protected, a $\mathbb{Z}_2\times\mathbb{Z}_2$ invariant~\cite{gong2018TopologicalPhasesNonHermitian}. With time reversal, reality becomes the chiral condition Eq.~\eqref{eq:chiral-condition}, which assigns each real mode a charge and prevents two modes of the same charge from leaving the real axis. The protected quantity is then the net charge $Q_{0,\pi}$, an integer.
In our model, where $\nu_{0,\pi}\in\{0,1\}$, the two carry the same information. The difference appears in a chiral-symmetric channel with next-nearest unit-cell couplings, which realizes $\nu_0=2$. This model is discussed in the SM~\cite{SM}, where we show that the two modes at each edge carry the same charge, so they stay on the real axis even though their number is even; short of closing the bulk gap, only breaking the chiral symmetry (e.g., via a local boundary gate) trivializes them.

\prlsec{Localized edge modes} Unlike the strong $0$ and $\pi$ modes of the unitary chain~\cite{thakurathi2013FloquetGenerationMajorana,khemani2016PhaseStructureDriven}, the edge modes here decay because they are normal modes of the dissipative dynamics with eigenvalue $|\lambda_{\rm edge}|<1$~\cite{caspel2019DrivenDissipativeKitaevChain,xu2023LiouvilleMajorana,gogoi2026DissipationinducedMajarona}. We obtain $\lambda_{\rm edge}$ and the localization length in closed form in the SM~\cite{SM}, and find $|\lambda_{\rm edge}|>r_{xx}r_z$ whenever $r_{xx}<1$. The end Majoranas escape the Ising-layer dephasing, so an edge mode is damped less than the bulk, which decays as $r_{xx}r_z$ per period. 

The modes appear in the infinite-temperature autocorrelation $C_{\hat{O}}(nT)=\tr(\hat{O}^\dagger{\mathcal{E}^\dagger}^{n}[\hat{O}])/\tr(\hat{O}^\dagger\hat{O})$. For an edge operator such as $\gamma_1$ it outlasts that of a bulk operator (blue versus orange curves in Fig.~\ref{fig:obc-autocorr}) and, when $\pi$ modes are present, oscillates with period $2T$ [Fig.~\ref{fig:obc-autocorr}(c,d)]; the analytic prediction (dotted) agrees with the numerics. In the trivial phase outside the hatched region, there are no edge modes, and edge and bulk autocorrelations decay together [Fig.~\ref{fig:obc-autocorr}(a)]. Inside it, accidental modes also outlast the bulk~\cite{SM}, so a long-lived edge signal does not by itself identify a topological phase.

\prlsec{Loss of Gaussianity}
In our model, while the equations of motion for single Majoranas close, the dynamics is not Gaussian. For Lindbladians with jump operators linear in fermions, by contrast, Gaussian states remain Gaussian, and all correlations reduce to two-point functions~\cite{prosen2008third,barthel2022solvingQuasiFree,bravyi2005lagrangianLinearOptics}. Here, Wick's theorem fails after a single period. Starting from a Gaussian state $\rho_0$, let $\rho(T)$ be the state after one period, and consider the connected correlator $C_{mn} = \langle B_m B_n\rangle - \langle B_m\rangle\langle B_n\rangle$ in $\rho(T)$ of two bond operators $B_m = \gamma_{2m}\gamma_{2m+1}$ and $B_n$, with $|m-n|\geq 2$. Let $C^E_{mn}$ denote its exact value and $C^W_{mn}$ the value obtained by assuming that $\rho(T)$ is Gaussian, that is, by reducing $C_{mn}$ to two-point functions with Wick's theorem. The two differ by~\cite{SM}
\eq{\label{eq:wick-violation}C^E_{mn}-C^W_{mn} = r_z^4 (1-r_{xx}^4) g_0,}
where $g_0$ is the value of $C_{mn}$ for noiseless gates, which is nonzero for a generic Gaussian state. The difference has a simple origin: the dephasing that follows the Ising gate on bond $m$ damps $\gamma_{2m}$ and $\gamma_{2m+1}$ each by $r_{xx}$ but leaves their product $B_m$ unchanged. The same fact appears as an interaction in operator space. Viewing operator strings as Fock states of fermions~\cite{prosen2008third}, with site $j$ occupied when $\gamma_j$ is present, each gate damps a singly occupied bond and leaves a doubly occupied bond undamped. The channel is thus a Floquet version of a non-Hermitian Hubbard-type chain with a nearest-neighbor interaction of imaginary strength~\cite{medvedyeva2016ExactBetheAnsatz,SM}, and this interaction is the source of the non-Gaussian correlations.

%%%%%%%%%%%%%%%%%%%%%%%%%%%%%%%%%%%%%%%%%%

\prlsec{Discussion} We have introduced the Floquet quantum Ising channel, identified the topology of its single-Majorana sector, and established a bulk-boundary correspondence. Although the channel is interacting, conservation of operator size makes this sector exactly solvable. Generic two-qubit gates that respect fermion parity and time reversal, such as $Z_j Z_{j+1}$, would couple it to higher-weight operators. In unitary chains, such perturbations turn strong $0$ and $\pi$ modes into almost strong modes with parametrically long lifetimes~\cite{yatesMitra2019almostSZMfloquet,yeh2023DecayRatesAlmostSZM}. In the channel, where the edge modes already decay, two questions arise: whether such couplings only add to the decay while the edge signal stays locked at $0$ or $\pi$, and what replaces the chiral charge once the sector no longer closes. Krylov methods developed for almost strong modes~\cite{yates2021krylov,yeh2024UniversalModelFloquet} offer one route. Our approach also extends beyond one dimension, since the single-Majorana sector closes for circuits of two-Majorana gates in any geometry. One can then ask whether the chiral edge modes of two-dimensional anomalous Floquet circuits~\cite{rudner2013anomalous} retain their invariants under dephasing. More broadly, it would be interesting to find interaction-induced topology in Floquet channels, as recently shown for static Lindbladians~\cite{chaduteau2026TopologyDecoherence,chaduteau2026noise}.

Experimentally, randomly inserting $Z$ and $XX$ errors with probabilities $p_z$ and $p_{xx}$ after the corresponding gates of a kicked Ising circuit, and averaging over realizations, would emulate our channel on existing processors~\cite{mi2022noise,samanta2025IsolatedZeroMode}. The chiral charge, defined through left eigenvectors, is not directly accessible. Topological edge modes could instead be distinguished from accidental ones by the pinning of $\arg\lambda$. Under chiral-symmetry-preserving deformations that keep the bulk gap open, for example, tuning $\theta_z$, an accidental pair passes through an exceptional point, after which the edge autocorrelation oscillates at a frequency distinct from $0$ or $\pi/T$. A topological mode cannot do this.

%%%%%%%%%%%%%%%%%%%%%%%%%%%%%%%%%%%%%%%%%%
\prlsec{Acknowledgments}
We thank Alexandre Chaduteau and Rahul Roy for insightful discussions. This work was supported by the U.S. Department of Energy, Office of Science, Office of Advanced Scientific Computing Research, through the Exploratory Research for Extreme Scale Science (EXPRESS) program under Award No. DE-SC0026216 (S.C., A.P.) and by the U.S. Department of Energy, Office of Science, Basic Energy Sciences, under Award No. DE-SC0010821 (A.M.).

%%===================================================
%		BIBLIOGRAPHY
%%===================================================

\let\oldaddcontentsline\addcontentsline% Store \addcontentsline
\renewcommand{\addcontentsline}[3]{}% Make \addcontentsline a no-op
\bibliography{ref}

@misc{SM,
Note = {See Supplemental Material (SM), which includes Refs.- \cite{lidarrev,liu2023krylov,schwarz2016heisenbergEquation,wilde2017quantum,surace2022gaussianLecNotes}, for detailed winding number calculation, analytical expressions of the edge modes, a model realizing higher winding numbers, details of Wick's theorem calculation, and an effective model behind the origin of non-Gaussian correlations. }
}

@misc{lidarrev,
       author = {{Lidar}, Daniel A.},
        title = "{Lecture Notes on the Theory of Open Quantum Systems}",
      journal = {arXiv e-prints},
         year = 2019,
        month = feb,
archivePrefix = {arXiv},
       eprint = {1902.00967},
 primaryClass = {quant-ph}
}

@article{yeh2024UniversalModelFloquet,
  title         = {Universal model of {Floquet} operator {Krylov} space},
  author        = {Yeh, Hsiu-Chung and Mitra, Aditi},
  journal       = {Phys. Rev. B},
  volume        = {110},
  number        = {15},
  pages         = {155109},
  year          = {2024},
  doi           = {10.1103/PhysRevB.110.155109}
}

@article{samanta2025IsolatedZeroMode,
  title         = {Isolated zero mode in a quantum computer from a duality twist},
  author        = {Samanta, Sutapa and Wang, Derek S. and Rahmani, Armin and Mitra, Aditi},
  journal       = {Quantum},
  volume        = {9},
  pages         = {1957},
  year          = {2025},
  doi           = {10.22331/q-2025-12-30-1957}
}

@article{jiang2011MajoranaFermionsEquilibrium,
  title         = {Majorana Fermions in Equilibrium and in Driven Cold-Atom Quantum Wires},
  author        = {Jiang, Liang and Kitagawa, Takuya and Alicea, Jason and Akhmerov, A. R. and Pekker, David and Refael, Gil and Cirac, J. Ignacio and Demler, Eugene and Lukin, Mikhail D. and Zoller, Peter},
  journal       = {Phys. Rev. Lett.},
  volume        = {106},
  number        = {22},
  pages         = {220402},
  year          = {2011},
  doi           = {10.1103/PhysRevLett.106.220402}
}

@article{harper2020TopologyBrokenSymmetry,
  title         = {Topology and Broken Symmetry in {Floquet} Systems},
  author        = {Harper, Fenner and Roy, Rahul and Rudner, Mark S. and Sondhi, S. L.},
  journal       = {Annu. Rev. Condens. Matter Phys.},
  volume        = {11},
  pages         = {345--368},
  year          = {2020},
  doi           = {10.1146/annurev-conmatphys-031218-013721}
}

@article{asboth2013BulkboundaryCorrespondenceChiral,
  title         = {Bulk-boundary correspondence for chiral symmetric quantum walks},
  author        = {Asb{\'o}th, J{\'a}nos K. and Obuse, Hideaki},
  journal       = {Phys. Rev. B},
  volume        = {88},
  number        = {12},
  pages         = {121406(R)},
  year          = {2013},
  doi           = {10.1103/PhysRevB.88.121406}
}

@article{kemp2017LongCoherenceTimes,
  title         = {Long coherence times for edge spins},
  author        = {Kemp, Jack and Yao, Norman Y. and Laumann, Christopher R. and Fendley, Paul},
  journal       = {J. Stat. Mech.: Theory Exp.},
  volume        = {2017},
  number        = {6},
  pages         = {063105},
  year          = {2017},
  doi           = {10.1088/1742-5468/aa73f0}
}

@article{else2017PrethermalStrongZero,
  title         = {Prethermal Strong Zero Modes and Topological Qubits},
  author        = {Else, Dominic V. and Fendley, Paul and Kemp, Jack and Nayak, Chetan},
  journal       = {Phys. Rev. X},
  volume        = {7},
  number        = {4},
  pages         = {041062},
  year          = {2017},
  doi           = {10.1103/PhysRevX.7.041062}
}

@article{yates2020LifetimeAlmostStrong,
  title         = {Lifetime of Almost Strong Edge-Mode Operators in One-Dimensional, Interacting, Symmetry Protected Topological Phases},
  author        = {Yates, Daniel J. and Abanov, Alexander G. and Mitra, Aditi},
  journal       = {Phys. Rev. Lett.},
  volume        = {124},
  number        = {20},
  pages         = {206803},
  year          = {2020},
  doi           = {10.1103/PhysRevLett.124.206803}
}

@ARTICLE{mi2022noise,
       author = {{Mi}, X. and {Sonner}, M. and {Niu}, M.~Y. and {Lee}, K.~W. and {Foxen}, B. and {Acharya}, R. and {Aleiner}, I. and {Andersen}, T.~I. and {Arute}, F. and {Arya}, K. and et al.},
        title = "{Noise-resilient edge modes on a chain of superconducting qubits}",
      journal = {Science},
         year = 2022,
        month = nov,
       volume = {378},
       number = {6621},
        pages = {785-790},
          doi = {10.1126/science.abq5769}
}

@ARTICLE{mi2022time,
       author = {{Mi}, Xiao and {Ippoliti}, Matteo and {Quintana}, Chris and {Greene}, Ami and {Chen}, Zijun and {Gross}, Jonathan and {Arute}, Frank and {Arya}, Kunal and {Atalaya}, Juan and {Babbush}, Ryan and et al.},
        title = "{Time-crystalline eigenstate order on a quantum processor}",
      journal = {Nature},
         year = 2022,
        month = jan,
       volume = {601},
       number = {7894},
        pages = {531-536},
          doi = {10.1038/s41586-021-04257-w}
}

@article{liu2022sym,
  title = {Symmetry and topological classification of Floquet non-Hermitian systems},
  author = {Liu, Chun-Hui and Hu, Haiping and Chen, Shu},
  journal = {Phys. Rev. B},
  volume = {105},
  issue = {21},
  pages = {214305},
  numpages = {30},
  year = {2022},
  month = {Jun},
  publisher = {American Physical Society},
  doi = {10.1103/PhysRevB.105.214305},
  url = {https://link.aps.org/doi/10.1103/PhysRevB.105.214305}
}

@article{mochizuki2020non,
  title = {Bulk-edge correspondence in nonunitary Floquet systems with chiral symmetry},
  author = {Mochizuki, Ken and Kim, Dakyeong and Kawakami, Norio and Obuse, Hideaki},
  journal = {Phys. Rev. A},
  volume = {102},
  issue = {6},
  pages = {062202},
  numpages = {11},
  year = {2020},
  month = {Dec},
  publisher = {American Physical Society},
  doi = {10.1103/PhysRevA.102.062202},
  url = {https://link.aps.org/doi/10.1103/PhysRevA.102.062202}
}

@article{sa2023sym,
  title = {Symmetry Classification of Many-Body Lindbladians: Tenfold Way and Beyond},
  author = {S{\'a}, Lucas and Ribeiro, Pedro and Prosen, Toma{\ifmmode \check{z}\else \v{z}\fi{}}},
  journal = {Phys. Rev. X},
  volume = {13},
  issue = {3},
  pages = {031019},
  numpages = {22},
  year = {2023},
  month = {Aug},
  publisher = {American Physical Society},
  doi = {10.1103/PhysRevX.13.031019},
  url = {https://link.aps.org/doi/10.1103/PhysRevX.13.031019}
}

@article{kawabata2023sym,
  title = {Symmetry of Open Quantum Systems: Classification of Dissipative Quantum Chaos},
  author = {Kawabata, Kohei and Kulkarni, Anish and Li, Jiachen and Numasawa, Tokiro and Ryu, Shinsei},
  journal = {PRX Quantum},
  volume = {4},
  issue = {3},
  pages = {030328},
  numpages = {38},
  year = {2023},
  month = {Aug},
  publisher = {American Physical Society},
  doi = {10.1103/PRXQuantum.4.030328},
  url = {https://link.aps.org/doi/10.1103/PRXQuantum.4.030328}
}

@article{asboth2014ChiralSymmetryBulkboundary,
  title = {Chiral Symmetry and Bulk-Boundary Correspondence in Periodically Driven One-Dimensional Systems},
  author = {Asb{\'o}th, J. K. and Tarasinski, B. and Delplace, P.},
  year = 2014,
  month = sep,
  journal = {Physical Review B},
  volume = {90},
  number = {12},
  pages = {125143},
  issn = {1098-0121, 1550-235X},
  doi = {10.1103/PhysRevB.90.125143},
  copyright = {http://link.aps.org/licenses/aps-default-license},
  langid = {english}
}

@article{bravyi2005lagrangianLinearOptics,
author  = {Bravyi, Sergey},
  title   = {Lagrangian representation for fermionic linear optics},
  journal = {Quantum Information and Computation},
  volume  = {5},
  number  = {3},
  pages   = {216--238},
  year    = {2005},
  doi     = {10.48550/arXiv.quant-ph/0404180},
  eprint  = {quant-ph/0404180},
  archivePrefix = {arXiv},
  primaryClass  = {quant-ph}
}

@article{surace2022gaussianLecNotes,
	title = {Fermionic Gaussian states: an introduction to numerical approaches},
	pages = {54},
	author = {Surace, Jacopo and Tagliacozzo, Luca},
	journal = {SciPost Phys. Lect. Notes},
	year = {2022},
	publisher = {SciPost},
	doi = {10.21468/SciPostPhysLectNotes.54},
	url = {https://scipost.org/10.21468/SciPostPhysLectNotes.54}
}

@article{medvedyeva2016ExactBetheAnsatz,
  title = {Exact Bethe Ansatz Spectrum of a Tight-Binding Chain with Dephasing Noise},
  author = {Medvedyeva, Mariya V. and Essler, Fabian H. L. and Prosen, Toma{\ifmmode \check{z}\else \v{z}\fi{}}},
  journal = {Phys. Rev. Lett.},
  volume = {117},
  issue = {13},
  pages = {137202},
  numpages = {6},
  year = {2016},
  month = {Sep},
  publisher = {American Physical Society},
  doi = {10.1103/PhysRevLett.117.137202},
  url = {https://link.aps.org/doi/10.1103/PhysRevLett.117.137202}
}

@article{liu2023krylov,
  title = {Krylov complexity in open quantum systems},
  author = {Liu, Chang and Tang, Haifeng and Zhai, Hui},
  journal = {Phys. Rev. Res.},
  volume = {5},
  issue = {3},
  pages = {033085},
  numpages = {7},
  year = {2023},
  month = {Aug},
  publisher = {American Physical Society},
  doi = {10.1103/PhysRevResearch.5.033085},
  url = {https://link.aps.org/doi/10.1103/PhysRevResearch.5.033085}
}

@article{prosen2008third,
  title={Third quantization: a general method to solve master equations for quadratic open Fermi systems},
  author={Prosen, Toma{\v{z}}},
  journal={New Journal of Physics},
  volume={10},
  number={4},
  pages={043026},
  year={2008},
  doi={10.1088/1367-2630/10/4/043026}
}

@article{cardosoMitra2025gaplessTopology,
  title = {Gapless Floquet topology},
  author = {Cardoso, Gabriel and Yeh, Hsiu-Chung and Korneev, Leonid and Abanov, Alexander G. and Mitra, Aditi},
  journal = {Phys. Rev. B},
  volume = {111},
  issue = {12},
  pages = {125162},
  numpages = {19},
  year = {2025},
  month = {Mar},
  publisher = {American Physical Society},
  doi = {10.1103/PhysRevB.111.125162},
  url = {https://link.aps.org/doi/10.1103/PhysRevB.111.125162}
}

@article{shibata2019dissipativeIsing,
  title = {Dissipative quantum Ising chain as a non-Hermitian Ashkin-Teller model},
  author = {Shibata, Naoyuki and Katsura, Hosho},
  journal = {Phys. Rev. B},
  volume = {99},
  issue = {22},
  pages = {224432},
  numpages = {8},
  year = {2019},
  month = {Jun},
  publisher = {American Physical Society},
  doi = {10.1103/PhysRevB.99.224432},
  url = {https://link.aps.org/doi/10.1103/PhysRevB.99.224432}
}

@article{zhang2022digital,
  title={Digital quantum simulation of Floquet symmetry-protected topological phases},
  author={Zhang, Xu and Jiang, Wenjie and Deng, Jinfeng and Wang, Ke and Chen, Jiachen and Zhang, Pengfei and Ren, Wenhui and Dong, Hang and Xu, Shibo and Gao, Yu and others},
  journal={Nature},
  volume={607},
  number={7919},
  pages={468--473},
  year={2022},
  doi     = {10.1038/s41586-022-04854-3},
  publisher={Nature Publishing Group UK, London}
}

@article{barthel2022solvingQuasiFree,
  title = {Solving Quasi-Free and Quadratic {{Lindblad}} Master Equations for Open Fermionic and Bosonic Systems},
  author = {Barthel, Thomas and Zhang, Yikang},
  year = 2022,
  month = nov,
  journal = {Journal of Statistical Mechanics: Theory and Experiment},
  volume = {2022},
  number = {11},
  pages = {113101},
  publisher = {{IOP Publishing and SISSA}},
  issn = {1742-5468},
  doi = {10.1088/1742-5468/ac8e5c},
  url = {https://doi.org/10.1088/1742-5468/ac8e5c},
  urldate = {2026-02-04},
  langid = {english}
}

@misc{pocklington2026insights,
  title = {Insights into Decohered Critical States Using an Exact Solution to Matchgate Circuits with {{Pauli}} Noise},
  author = {Pocklington, Andrew and Clerk, Aashish A.},
  year = 2026,
  month = apr,
  number = {arXiv:2604.18996},
  eprint = {2604.18996},
  primaryclass = {quant-ph},
  publisher = {arXiv},
  archiveprefix = {arXiv}
}

@article{schwarz2016heisenbergEquation,
  title = {Lindblad-driven discretized leads for nonequilibrium steady-state transport in quantum impurity models: Recovering the continuum limit},
  author = {Schwarz, F. and Goldstein, M. and Dorda, A. and Arrigoni, E. and Weichselbaum, A. and von Delft, J.},
  journal = {Phys. Rev. B},
  volume = {94},
  issue = {15},
  pages = {155142},
  numpages = {21},
  year = {2016},
  month = {Oct},
  publisher = {American Physical Society},
  doi = {10.1103/PhysRevB.94.155142},
  url = {https://link.aps.org/doi/10.1103/PhysRevB.94.155142}
}

@book{wilde2017quantum,
  author    = {Wilde, Mark M.},
  title     = {Quantum Information Theory},
  edition   = {2},
  publisher = {Cambridge University Press},
  address   = {Cambridge, UK},
  year      = {2017},
  doi       = {10.1017/9781316809976},
  isbn      = {978-1-107-17616-4}
}

@article{buca2012NoteSymmetryReductions,
  title = {A Note on Symmetry Reductions of the {{Lindblad}} Equation: {{Transport}} in Constrained Open Spin Chains},
  author = {Bu{\v c}a, Berislav and Prosen, Toma{\v z}},
  year = 2012,
  journal = {New Journal of Physics},
  volume = {14},
  pages = {13},
  issn = {13672630},
  doi = {10.1088/1367-2630/14/7/073007}
}

@article{albert2014SymmetriesConservedQuantities,
  title = {Symmetries and Conserved Quantities in {{Lindblad}} Master Equations},
  author = {Albert, Victor V and Jiang, Liang},
  year = 2014,
  journal = {Physical Review A - Atomic, Molecular, and Optical Physics},
  volume = {89},
  number = {2},
  pages = {22118},
  issn = {10502947},
  doi = {10.1103/PhysRevA.89.022118}
}

@article{zunkovic2014ClosedHierarchyCorrelations,
  title = {Closed Hierarchy of Correlations in {{Markovian}} Open Quantum Systems},
  author = {{\v Z}unkovi{\v c}, Bojan},
  year = 2014,
  month = jan,
  journal = {New Journal of Physics},
  volume = {16},
  number = {1},
  pages = {013042},
  issn = {1367-2630},
  doi = {10.1088/1367-2630/16/1/013042},
  copyright = {http://iopscience.iop.org/info/page/text-and-data-mining}
}

@article{thakurathi2013FloquetGenerationMajorana,
  title = {Floquet Generation of {{Majorana}} End Modes and Topological Invariants},
  author = {Thakurathi, Manisha and Patel, Aavishkar A. and Sen, Diptiman and Dutta, Amit},
  year = 2013,
  month = oct,
  journal = {Physical Review B},
  volume = {88},
  number = {15},
  pages = {155133},
  issn = {1098-0121, 1550-235X},
  doi = {10.1103/PhysRevB.88.155133},
  copyright = {http://link.aps.org/licenses/aps-default-license},
  langid = {english}
}

@article{khemani2016PhaseStructureDriven,
  title = {Phase {{Structure}} of {{Driven Quantum Systems}}},
  author = {Khemani, Vedika and Lazarides, Achilleas and Moessner, Roderich and Sondhi, S. L.},
  year = 2016,
  month = jun,
  journal = {Physical Review Letters},
  volume = {116},
  number = {25},
  pages = {250401},
  publisher = {American Physical Society},
  doi = {10.1103/PhysRevLett.116.250401}
}

@article{ashidaUeda2020NonHermitianReview,
  title = {Non-{{Hermitian}} Physics},
  author = {Ashida, Yuto and Gong, Zongping and Ueda, Masahito},
  year = {2020},
  journal = {Advances in Physics},
  volume = {69},
  number = {3},
  pages = {249--435},
  issn = {14606976},
  doi = {10.1080/00018732.2021.1876991}
}

@article{gong2018TopologicalPhasesNonHermitian,
  title = {Topological {{Phases}} of {{Non-Hermitian Systems}}},
  author = {Gong, Zongping and Ashida, Yuto and Kawabata, Kohei and Takasan, Kazuaki and Higashikawa, Sho and Ueda, Masahito},
  year = {2018},
  month = sep,
  journal = {Physical Review X},
  volume = {8},
  number = {3},
  pages = {031079},
  issn = {2160-3308},
  doi = {10.1103/PhysRevX.8.031079},
  langid = {english},
}

@article{kawabata2019SymmetryTopology38fold,
  title = {Symmetry and {{Topology}} in {{Non-Hermitian Physics}}},
  author = {Kawabata, Kohei and Shiozaki, Ken and Ueda, Masahito and Sato, Masatoshi},
  year = {2019},
  month = oct,
  journal = {Physical Review X},
  volume = {9},
  number = {4},
  pages = {041015},
  issn = {2160-3308},
  doi = {10.1103/PhysRevX.9.041015},
  langid = {english},
}

@article{altland2021symmetryClassFermionic,
  title = {Symmetry Classes of Open Fermionic Quantum Matter},
  author = {Altland, Alexander and Fleischhauer, Michael and Diehl, Sebastian},
  journal = {Phys. Rev. X},
  volume = {11},
  issue = {2},
  pages = {021037},
  numpages = {27},
  year = {2021},
  month = {May},
  publisher = {American Physical Society},
  doi = {10.1103/PhysRevX.11.021037},
  url = {https://link.aps.org/doi/10.1103/PhysRevX.11.021037}
}

@article{lieuCooper2020TenfoldWayLindblad,
  title = {Tenfold Way for Quadratic Lindbladians},
  author = {Lieu, Simon and McGinley, Max and Cooper, Nigel R.},
  journal = {Phys. Rev. Lett.},
  volume = {124},
  issue = {4},
  pages = {040401},
  numpages = {6},
  year = {2020},
  month = {Jan},
  publisher = {American Physical Society},
  doi = {10.1103/PhysRevLett.124.040401},
  url = {https://link.aps.org/doi/10.1103/PhysRevLett.124.040401}
}

@ARTICLE{agarwal1973,
       author = {{Agarwal}, G.~S.},
        title = "{Open quantum Markovian systems and the microreversibility}",
      journal = {Zeitschrift fur Physik},
         year = 1973,
        month = oct,
       volume = {258},
       number = {5},
        pages = {409-422},
          doi = {10.1007/BF01391504},
       adsurl = {https://scixplorer.org/abs/1973ZPhy..258..409A}
}

@article{roberts2021,
  title = {Hidden Time-Reversal Symmetry, Quantum Detailed Balance and Exact Solutions of Driven-Dissipative Quantum Systems},
  author = {Roberts, David and Lingenfelter, Andrew and Clerk, A.A.},
  journal = {PRX Quantum},
  volume = {2},
  issue = {2},
  pages = {020336},
  numpages = {33},
  year = {2021},
  month = {Jun},
  publisher = {American Physical Society},
  doi = {10.1103/PRXQuantum.2.020336},
  url = {https://link.aps.org/doi/10.1103/PRXQuantum.2.020336}
}

@ARTICLE{chaduteau2026noise,
       author = {{Chaduteau}, Alexandre and {Lee}, Derek K.~K. and {Schindler}, Frank and {Prem}, Abhinav},
        title = "{Noise-Induced Topology in Chiral Quantum Walks}",
      journal = {arXiv e-prints},
         year = 2026,
        month = nov,
          eid = {arXiv:2611.05471},
        pages = {arXiv:2611.05471},
archivePrefix = {arXiv},
       eprint = {2611.05471},
 primaryClass = {quant-ph},
       adsurl = {https://scixplorer.org/abs/2026arXiv261105471C}
}

@article{rudner2013anomalous,
  title = {Anomalous Edge States and the Bulk-Edge Correspondence for Periodically Driven Two-Dimensional Systems},
  author = {Rudner, Mark S. and Lindner, Netanel H. and Berg, Erez and Levin, Michael},
  journal = {Phys. Rev. X},
  volume = {3},
  issue = {3},
  pages = {031005},
  numpages = {15},
  year = {2013},
  month = {Jul},
  publisher = {American Physical Society},
  doi = {10.1103/PhysRevX.3.031005},
  url = {https://link.aps.org/doi/10.1103/PhysRevX.3.031005}
}

@article{yates2021krylov,
  title = {Strong and almost strong modes of Floquet spin chains in Krylov subspaces},
  author = {Yates, Daniel J. and Mitra, Aditi},
  journal = {Phys. Rev. B},
  volume = {104},
  issue = {19},
  pages = {195121},
  numpages = {17},
  year = {2021},
  month = {Nov},
  publisher = {American Physical Society},
  doi = {10.1103/PhysRevB.104.195121},
  url = {https://link.aps.org/doi/10.1103/PhysRevB.104.195121}
}

@article{carmichael1976,
  title={Detailed balance in open quantum Markoffian systems},
  author={Carmichael, HJ and Walls, DF},
  journal={Zeitschrift f{\"u}r Physik B Condensed Matter},
  volume={23},
  number={3},
  pages={299--306},
  year={1976},
  publisher={Springer}
}

@article{xu2023LiouvilleMajorana,
  title = {Dissipation-Induced {{Liouville-Majorana}} Modes in Open Quantum System},
  author = {Xu, Xing-Shuo and Zhou, Xiang-Fa and Guo, Guang-Can and Zhou, Zheng-Wei},
  year = 2023,
  month = oct,
  journal = {Physical Review Research},
  volume = {5},
  number = {4},
  pages = {043004},
  issn = {2643-1564},
  doi = {10.1103/PhysRevResearch.5.043004},
  langid = {english}
}

@article{caspel2019DrivenDissipativeKitaevChain,
  title = {Dynamical signatures of topological order in the driven-dissipative Kitaev chain},
	pages = {026},
	author = {van Caspel, Moos and Tapias Arze, Sergio Enrique and Pérez Castillo, Isaac},
	journal = {SciPost Phys.},
	volume = {6},
	year = {2019},
	publisher = {SciPost},
	doi = {10.21468/SciPostPhys.6.2.026},
	url = {https://scipost.org/10.21468/SciPostPhys.6.2.026}
}

@article{gogoi2026DissipationinducedMajarona,
  title = {Dissipation-Induced {{Majarona}} 0- and {$\pi$} -Modes in a Driven {{Rashba}} Nanowire},
  author = {Gogoi, Koustabh and Nag, Tanay and Ghosh, Arnob Kumar},
  year = 2026,
  month = feb,
  journal = {Physical Review B},
  volume = {113},
  number = {5},
  pages = {054301},
  issn = {2469-9950, 2469-9969},
  doi = {10.1103/fxs7-wdqp},
  langid = {english}
}

@article{royHarper2017floquetClassification,
  title = {Periodic table for Floquet topological insulators},
  author = {Roy, Rahul and Harper, Fenner},
  journal = {Phys. Rev. B},
  volume = {96},
  issue = {15},
  pages = {155118},
  numpages = {16},
  year = {2017},
  month = {Oct},
  publisher = {American Physical Society},
  doi = {10.1103/PhysRevB.96.155118},
  url = {https://link.aps.org/doi/10.1103/PhysRevB.96.155118}
}

@article{verresen2018TopologyEdgeModes,
  title = {Topology and Edge Modes in Quantum Critical Chains},
  author = {Verresen, Ruben and Jones, Nick G. and Pollmann, Frank},
  journal = {Phys. Rev. Lett.},
  volume = {120},
  issue = {5},
  pages = {057001},
  numpages = {5},
  year = {2018},
  month = {Jan},
  publisher = {American Physical Society},
  doi = {10.1103/PhysRevLett.120.057001},
  url = {https://link.aps.org/doi/10.1103/PhysRevLett.120.057001}
}

@article{melkani2023DegeneraciesSymmetryBreaking,
  title = {Degeneracies and Symmetry Breaking in Pseudo-{{Hermitian}} Matrices},
  author = {Melkani, Abhijeet},
  year = 2023,
  month = apr,
  journal = {Physical Review Research},
  volume = {5},
  number = {2},
  pages = {023035},
  issn = {2643-1564},
  doi = {10.1103/PhysRevResearch.5.023035},
  langid = {english}
}

@article{zhou2020NonHermitianFloquetTopological,
  title = {Non-{{Hermitian Floquet}} Topological Superconductors with Multiple {{Majorana}} Edge Modes},
  author = {Zhou, Longwen},
  year = 2020,
  month = jan,
  journal = {Physical Review B},
  volume = {101},
  number = {1},
  pages = {014306},
  publisher = {American Physical Society},
  doi = {10.1103/PhysRevB.101.014306}
}

@article{zhou2023nonhermitianTopologyReview,
  title={Non-Hermitian Floquet topological matter—A review},
  author={Zhou, Longwen and Zhang, Da-Jian},
  journal={Entropy},
  volume={25},
  number={10},
  pages={1401},
  year={2023},
  publisher={MDPI}
}

@misc{chaduteau2026TopologyDecoherence,
  author        = {Chaduteau, Alexandre and Lee, Derek and Schindler, Frank and Prem, Abhinav},
  title         = {Topology from Decoherence},
  year          = {2026},
  eprint        = {2607.07801},
  archivePrefix = {arXiv},
  primaryClass  = {quant-ph}
}

@article{kochBudich2026LiouvillianTopologyNonreciprocal,
  title = {Liouvillian Topology and Nonreciprocal Dynamics in Open {{Floquet}} Chains},
  author = {Koch, Florian and Hu, Yu-Min and Budich, Jan Carl},
  year = 2026,
  month = jun,
  journal = {Physical Review Research},
  volume = {8},
  number = {2},
  pages = {023270},
  issn = {2643-1564},
  doi = {10.1103/284g-926d},
  langid = {english}
}

@article{chaduteau2026postselectedComparison,
  title = {Lindbladian versus {{Postselected}} Non-{{Hermitian Topology}}},
  author = {Chaduteau, Alexandre and Lee, Derek K. K. and Schindler, Frank},
  year = 2026,
  month = jan,
  journal = {Physical Review Letters},
  volume = {136},
  number = {1},
  pages = {016603},
  issn = {0031-9007, 1079-7114},
  doi = {10.1103/ljvt-w6hw},
  langid = {english}
}

@article{kitaev2001UnpairedMajoranaFermions,
  title = {Unpaired {{Majorana}} Fermions in Quantum Wires},
  author = {Kitaev, A Yu},
  year = 2001,
  month = oct,
  journal = {Physics-Uspekhi},
  volume = {44},
  number = {10S},
  pages = {131--136},
  issn = {1468-4780},
  doi = {10.1070/1063-7869/44/10S/S29},
  langid = {english}
}

@article{elseNayak2016timeCrystal,
  title = {Floquet Time Crystals},
  author = {Else, Dominic V. and Bauer, Bela and Nayak, Chetan},
  journal = {Phys. Rev. Lett.},
  volume = {117},
  issue = {9},
  pages = {090402},
  numpages = {5},
  year = {2016},
  month = {Aug},
  publisher = {American Physical Society},
  doi = {10.1103/PhysRevLett.117.090402},
  url = {https://link.aps.org/doi/10.1103/PhysRevLett.117.090402}
}

@article{vonkeyserlingk2016AbsoluteStabilitySpatiotemporal,
  title = {Absolute Stability and Spatiotemporal Long-Range Order in {{Floquet}} Systems},
  author = {Von Keyserlingk, C. W. and Khemani, Vedika and Sondhi, S. L.},
  year = 2016,
  month = aug,
  journal = {Physical Review B},
  volume = {94},
  number = {8},
  pages = {085112},
  issn = {2469-9950, 2469-9969},
  doi = {10.1103/PhysRevB.94.085112},
  copyright = {http://link.aps.org/licenses/aps-default-license},
  langid = {english}
}

@article{yeh2023DecayRatesAlmostSZM,
  title = {Decay Rates of Almost Strong Modes in {{Floquet}} Spin Chains beyond {{Fermi}}'s {{Golden Rule}}},
  author = {Yeh, Hsiu-Chung and Rosch, Achim and Mitra, Aditi},
  year = 2023,
  month = aug,
  journal = {Physical Review B},
  volume = {108},
  number = {7},
  pages = {075112},
  issn = {2469-9950, 2469-9969},
  doi = {10.1103/PhysRevB.108.075112},
  langid = {english}
}

@article{yatesMitra2019almostSZMfloquet,
  title = {Almost strong ($0,\ensuremath{\pi}$) edge modes in clean interacting one-dimensional Floquet systems},
  author = {Yates, Daniel J. and Essler, Fabian H. L. and Mitra, Aditi},
  journal = {Phys. Rev. B},
  volume = {99},
  issue = {20},
  pages = {205419},
  numpages = {13},
  year = {2019},
  month = {May},
  publisher = {American Physical Society},
  doi = {10.1103/PhysRevB.99.205419},
  url = {https://link.aps.org/doi/10.1103/PhysRevB.99.205419}
}
\let\addcontentsline\oldaddcontentsline

%%%%%%%%%%%%%%%%%%%% End of main text %%%%%%%%%%%%%%%%%%%%%%

%%===================================================
%			Supplementary Material
%%===================================================

\onecolumngrid 
\clearpage
\makeatletter 

\begin{center}   
	\textbf{\large Supplemental Material for ``Topology in the Floquet Quantum Ising Channel"}\\
	[1em]
	Sanket Chirame$^1$, Aditi Mitra$^{2}$, Abhinav Prem$^{1}$ \\[.1cm]
	{\itshape \small ${}^1$ Physics Program, Bard College, 30 Campus Road, Annandale-on-Hudson, New York 12504, USA\\ 
	${}^2$ Center for Quantum Phenomena, Department of Physics,\\ New York University, 726 Broadway, New York, New York 10003, USA\\}    
	(Dated: \today)\\[1cm]
\thispagestyle{titlepage} 
\end{center} 	
\setcounter{equation}{0} 
\setcounter{figure}{0} 
\setcounter{table}{0} 
\setcounter{page}{1} 
\setcounter{section}{0} 
\setcounter{tocdepth}{1} 
\renewcommand{\theequation}{S\arabic{equation}} 
\renewcommand{\thesection}{S.\Roman{section}}
\renewcommand{\thetable}{S\arabic{table}} 
\renewcommand\thefigure{S\arabic{figure}} 
\renewcommand{\theHtable}{Supplement.\thetable} 
\renewcommand{\theHfigure}{Supplement.\thefigure}

%%%%%%%%%%%%%%%%%%%%%%%%%%%%%%%%%
%%%%%%%%%%%%%%%%%%%%%%%%%%%%%%%%%
%\appendix
\onecolumngrid

\tableofcontents

\bigskip

In the Supplemental Material, we provide detailed calculations and additional results to support the findings in the main text. In Sec.~\ref{sec:channel}, we show that the brickwork Ising channel model in the main text can be used to represent arbitrary quantum channels with strong $\mathbb{Z}_2$ symmetry and nearest-neighbor couplings. The expressions for the bulk single-particle spectrum and winding numbers are derived in Sec.~\ref{sec:pbc-spectrum}. The analytical expressions for the localized edge modes are presented in Sec.~\ref{sec:edge-modes}, along with additional details on the non-Hermitian bulk-boundary correspondence. In Sec.~\ref{sec:nnnmodel}, we present a model with couplings across next-nearest unit cells that realize higher integer winding numbers. The detailed calculations of the Wick's theorem violation are presented in Sec.~\ref{sec:sup-wick}. In Sec.~\ref{sec:effective-model}, we derive the effective superoperator description of the many-body channel. 

%%%%%%%%%%%%%%%%%%%%%%%%%%%%%%%%%
%%%%%%%%%%%%%%%%%%%%%%%%%%%%%%%%%

\section{General brickwork quantum channel}
\label{sec:channel}
%review of Schrodinger and Heisenberg picture map and the CPTP conditions
We begin by briefly reviewing the quantum channel formalism for open quantum systems (see e.g. Ref.~\cite{lidarrev} for an extensive review). The state of an open quantum system is represented using a density matrix $\rho$, which is a positive operator satisfying $\tr{\rho}=1$. In the Schrodinger picture, the state evolves under the action of a quantum channel $\mathcal{E}$ as
\eq{\label{eq:osr}\rho \rightarrow \mathcal{E}(\rho) = \sum_a K_a \rho K_a^\dagger,}
where $K_a$ are known as Kraus operators. These Kraus operators obey the completeness condition 
\eq{\label{eq:cptp}\sum_a K_a^\dagger K_a = \mathbb{I},}
which ensures that the trace of the density matrix is preserved under the dynamics. The operator sum representation in Eq.~\eqref{eq:osr} guarantees that the quantum channel is a completely positive trace-preserving (CPTP) map that transforms the input state $\rho$ into another valid density matrix. 
In the Heisenberg picture, observables evolve under the adjoint channel $\mathcal{E}^\dagger$, defined by requiring $\tr(\mathcal{E}(\rho)A)=\tr(\rho\,\mathcal{E}^\dagger(A))$ for all $\rho$ and $A$.\footnote{All Kraus operators considered here are even under fermion parity. Formulations that treat parity-odd Kraus operators with graded commutators are discussed in Refs.~\cite{liu2023krylov,schwarz2016heisenbergEquation}.} Cyclicity of the trace then gives
\eq{ \label{eq:osr-heisen}A \rightarrow \mathcal{E}^\dagger(A) = \sum_a K_a^\dagger A K_a. }
According to Eq.~\eqref{eq:osr-heisen}, the identity operator $\mathbb{I}$ is invariant under the action of the adjoint channel. Hence, $\mathcal{E}^\dagger$ is a unital completely positive (UCP) map.

%Describe the conditions: strong z2 symmetry + nearest neighbor coupling  and Majorana relations
With this background, we obtain the general form of a quantum channel acting on a chain of Majorana fermions that satisfies two conditions. First, we require that the parity of fermions in the system remains conserved. This imposes strong $\mathbb{Z}_2$ symmetry on the quantum channel \cite{buca2012NoteSymmetryReductions,albert2014SymmetriesConservedQuantities}. As a result, each Kraus operator $K_a$ commutes with the fermion parity  $\hat{P}=\prod_{j=1}^N(-i\gamma_{2j-1}\gamma_{2j})$. Second, we require that the individual Kraus operators of the channel can only couple nearest-neighbor Majorana operators. Imposing this \emph{spatially local} structure naturally translates to a brick-work circuit architecture with even and odd layers. As a result, the full quantum channel decomposes into a set of ``local channel gates" written as
\eq{\mathcal{E}^\dagger := \mathcal{E}^\dagger_{\rm even}\mathcal{E}^\dagger_{\rm odd}=(\otimes_{j=1}^{N}\varepsilon^\dagger_{2j-1,2j})(\otimes_{j=1}^{N-1}\varepsilon^\dagger_{2j,2j+1}).}
Here, we chose open boundary conditions. Each of the individual gates $\varepsilon^\dagger_{i,i+1}$ obeys the strong $\mathbb{Z}_2$ symmetry (see Fig.~1 in the main text). In the following, we demonstrate that any such channel can be written as the Ising quantum channel with inhomogeneous couplings.

Let us consider a Kraus operator $K^\alpha_{j,j+1}$ (with $j\in\{1,2,\ldots 2N-1\})$ that acts on the nearest neighbor Majorana operators $\gamma_j$ and $\gamma_{j+1}$. The strong $Z_2$ symmetry implies that Kraus operators must be of the form 
\eq{\label{eq:uv-kraus-op}K^\alpha_{j,j+1} = u^\alpha_j I + v^\alpha_j\gamma_j\gamma_{j+1},}
where $v_j^\alpha,u_j^\alpha$ are complex coefficients. Here, the index $\alpha\in\{1,2\}$ labels two Kraus operators per elementary gate, which are sufficient for the dynamics on the two-dimensional space of symmetric operators \cite{wilde2017quantum}. The completeness relation in Eq.~\eqref{eq:cptp} requires that the coefficients must obey
\eq{\label{eq:uv-cptp}\sum_\alpha (|u_j^\alpha|^2 + |v_j^\alpha|^2) =1, \quad \text{and} \quad \sum_\alpha ({u_j^\alpha}^* v_j^\alpha - u_j^\alpha {v_j^\alpha}^* )=0.  }
The quantum channel can be completely specified by its action on the basis elements of the operator space. Parity conservation implies that the $\{\gamma_j,\gamma_{j+1}\}$ and $\{\mathbb{I},\gamma_j\gamma_{j+1}\}$ blocks are dynamically disconnected. The even-parity block evolves trivially as
\eq{\label{eq:uv-identity}\varepsilon_{j,j+1}^\dagger(\mathbb{I}) = \mathbb{I} , \qquad \varepsilon_{j,j+1}^\dagger (\gamma_j\gamma_{j+1})=\gamma_j\gamma_{j+1}.} 
For the rest of this Section, we focus on the odd-parity operators on two sites. Using Eq.~\eqref{eq:osr-heisen} and Eq.~\eqref{eq:uv-kraus-op}, the fermion linear operators evolve according to 
\eq{ \label{eq:uv-map} \eqsp{\gamma_{j} &\rightarrow  \sum_\alpha (|u_j^\alpha|^2 - |v_j^\alpha|^2 )\gamma_j + \sum_\alpha({u_j^\alpha}^*v_j^\alpha + u_j^\alpha {v_j^\alpha}^*)\gamma_{j+1}, \\
\gamma_{j+1} &\rightarrow  \sum_\alpha (|u_j^\alpha|^2 - |v_j^\alpha|^2 )\gamma_{j+1} - \sum_\alpha({u_j^\alpha}^*v_j^\alpha + u_j^\alpha {v_j^\alpha}^*)\gamma_{j}.}}
From this expression, we see that the operator dynamics depends only on two real parameters $x:=\sum_\alpha (|u_j^\alpha|^2 - |v_j^\alpha|^2 )$ and $y:=\sum_\alpha({u_j^\alpha}^*v_j^\alpha + u_j^\alpha {v_j^\alpha}^*)$. 
Furthermore, the completeness relation Eq.~\eqref{eq:uv-cptp} restricts them. Its second part states that $\sum_\alpha u^\alpha_j {v^\alpha_j}^*$ is real, so that $y = 2\sum_\alpha u^\alpha_j {v^\alpha_j}^*$. The Cauchy-Schwarz inequality, $\left|\sum_\alpha u^\alpha_j {v^\alpha_j}^*\right|^2 \le \left(\sum_\alpha |u^\alpha_j|^2\right)\left(\sum_\alpha |v^\alpha_j|^2\right)$, together with the first part of Eq.~\eqref{eq:uv-cptp}, then gives
\eq{\label{eq:x-y-condition}x^2+y^2 = \left(\sum_\alpha (|u_j^\alpha|^2 - |v_j^\alpha|^2 )\right)^2 + 4\left|\sum_\alpha u^\alpha_j {v^\alpha_j}^*\right|^2 \le \left(\sum_\alpha (|u_j^\alpha|^2 + |v_j^\alpha|^2)\right)^2 = 1.} As a result, the parameter pair $(x,y)$ lies inside a disk of unit radius in the two-dimensional parameter plane. In the following, we show that such a pair can always be represented in terms of the parameters of the Ising quantum channel.

The Kraus operators for the Ising channel gate acting on $j,j+1$ sites (see Eqs.~(1--3) in the main text) are given by 
\eq{M^{(0)}_{j,j+1} = \sqrt{1-p_j} \exp{\left(\frac{\theta_j}{2}\gamma_{j}\gamma_{j+1}\right)} , \quad \text{and} \quad M^{(1)}_{j,j+1} = \sqrt{p_j} \gamma_{j}\gamma_{j+1}\exp{\left(\frac{\theta_j}{2}\gamma_{j}\gamma_{j+1}\right)}.}
Here $p_j$ is the probability of dephasing and $\theta_j$ is the unitary rotation angle. In terms of these operators, the channel-gate becomes 
\eq{\varepsilon^{\dagger}_{j,j+1}[A] = \sum_{\alpha=0,1} M_{j,j+1}^{(\alpha)\dagger}\, A\, M_{j,j+1}^{(\alpha)} .}
The action of this channel on Majorana operators can be obtained using Eq.~\eqref{eq:osr-heisen} and fermionic anti-commutation relations as
\eq{\label{eq:p-theta-action}\eqsp{\gamma_j &\rightarrow (1-2p_j)\cos{\theta_j}\gamma_j + (1-2p_j)\sin{\theta_j}\gamma_{j+1},\\
\gamma_{j+1} &\rightarrow (1-2p_j)\cos{\theta_j}\gamma_{j+1} - (1-2p_j)\sin{\theta_j}\gamma_{j}
.}}
Comparing this result with Eq.~\eqref{eq:uv-map} and the constraint imposed by Eq.~\eqref{eq:x-y-condition}, we observe that every set of parameters $\{u^\alpha,v^\alpha\}$ can be captured by appropriately chosen value of $p\in[0,1]$ and $\theta \in [0,\pi]$. Additionally, $p>1/2$ only adds an overall minus sign to all terms and is equivalent to a global application of the Parity operator (or a global spin flip on qubits). As a result, it is sufficient to consider $0\le p \le 1/2$ and $0\le\theta\le \pi$ to obtain the phase diagram of the model. 

Finally, we note that, by construction, this channel is unital and obeys the strong symmetry condition:
\eq{\label{eq:p-theta-two-site}\mathbb{I}\rightarrow \mathbb{I}, \qquad\gamma_j\gamma_{j+1} \rightarrow \gamma_{j}\gamma_{j+1}.}
Each gate with $0<p_j<1$ is a mixture of two unitary conjugations, $\varepsilon^\dagger_{j,j+1}[\hat O]=(1-p_j)V_0^\dagger\hat OV_0+p_jV_1^\dagger\hat OV_1$, with $V_0=e^{\theta_j\gamma_j\gamma_{j+1}/2}$ and $V_1=\gamma_j\gamma_{j+1}V_0$. The triangle inequality gives $\|\varepsilon^\dagger_{j,j+1}[\hat O]\|_2\le\|\hat O\|_2$, with equality only if $\hat O$ commutes with $\gamma_j\gamma_{j+1}$, in which case the gate leaves $\hat O$ unchanged. An eigenoperator of $\mathcal E^\dagger$ with $|\lambda|=1$ must saturate this bound at every gate. It therefore commutes with every bilinear $\gamma_j\gamma_{j+1}$, and since these generate all parity-even operators, it is a combination of $\mathbb{I}$ and $\hat P$. Hence, for $0<p_z,p_{xx}\le 1/2$ and any angles, the only eigenvalue of $\mathcal E^\dagger$ on the unit circle is $\lambda=1$, with eigenspace spanned by $\mathbb{I}$ and $\hat P$.

In summary, every channel built from strongly $\mathbb{Z}_2$-symmetric gates on nearest-neighbor pairs of Majoranas reduces to the model of the main text, with site-dependent $\theta_j$ and $p_j$. We consider only uniform couplings. Spatially inhomogeneous dissipation is an interesting direction for future work.

\subsection{Jordan-Wigner transformation}

%Show that the model maps to kicked Ising channel, which can be implemented on qubits
In this Section, we use the Jordan-Wigner transformation to map Majorana fermions onto spin-1/2 particles. The resulting channel acting on spins is a dissipative version of the Floquet transverse field Ising model \cite{thakurathi2013FloquetGenerationMajorana,khemani2016PhaseStructureDriven}. This equivalent description will be more amenable to implementation on qubit-based quantum device platforms.

We define the Pauli operators $X_j$ and $Z_j$ acting on a qubit at site $j$ as
\eq{\label{eq:jordan-wigner}Z_j = -i\gamma_{2j-1}\gamma_{2j}, \quad \text{and} \quad X_j = \prod_{l=1}^{j-1} (-i\gamma_{2l-1}\gamma_{2l})\gamma_{2j-1}.}
The fermion parity operator maps to the global spin flip operator $\hat{P}=\prod_{j=1}^N Z_j$. We now use the coupling $p_j,\theta_j$ specified for the fermion model in the main text. The terms in the even layers corresponding to the transverse field terms $\theta_{2j-1}=\theta_{z}, p_{2j-1}=p_z$ are implemented by 
\eq{{\varepsilon^z_{j}}^\dagger[\hat{O}] = (1-p_z)e^{-i\frac{\theta_{z}}{2}Z_j} \hat{O} e^{i\frac{\theta_{z}}{2}Z_j} + p_z Z_j e^{-i\frac{\theta_{z}}{2}Z_j} \hat{O} e^{i\frac{\theta_{z}}{2}Z_j} Z_j.}
Similarly, the Ising coupled terms in the odd layer with $\theta_{2j}=\theta_{xx}, p_{2j}=p_{xx}$ are given by 
\eq{\eqsp{{\varepsilon^{xx}_{j}}^\dagger[\hat{O}] = (1-p_{xx})e^{-i\frac{\theta_{xx}}{2}X_jX_{j+1}} \hat{O} e^{i\frac{\theta_{xx}}{2}X_jX_{j+1}} + p_{xx} X_{j}X_{j+1}e^{-i\frac{\theta_{xx}}{2}X_jX_{j+1}} &\hat{O} e^{i\frac{\theta_{xx}}{2}X_jX_{j+1}} X_jX_{j+1}, \\ &\text{for } j=1,2,\ldots N-1.}}
The channel describing one Floquet period is obtained by composing these elementary gates as 
\eq{\mathcal{E}^\dagger = \left(\otimes_{j=1}^N {\varepsilon^z_{j}}^\dagger\right) \ \left( \otimes_{j=1}^{N-1} {\varepsilon^{xx}_{j}}^\dagger \right)  .} 

While mapping fermions to spin-1/2 particles, special care needs to be taken at the boundaries. The Jordan-Wigner transformation in Eq.~\eqref{eq:jordan-wigner} is a non-local operation that maps local boundary terms in the spin description to non-local fermionic terms and vice versa. Specifically, the local fermion Kraus operators of the form $\gamma_{1}\gamma_{2N}$ considered in the main text are mapped to non-local spin operators as
\eq{\gamma_1\gamma_{2N} =-i X_1 \left(\prod_{j=1}^N Z_j \right)X_N.}
Whereas a few-body spin operator that is more accessible on qubit platforms is equivalent to a non-local string of Majorana operators given by
\eq{X_1X_N = -i \left(\prod_{j=1}^N -i\gamma_{2j-1}\gamma_{2j}\right) \ \gamma_{1}\gamma_{2N}}

In this work, we always consider local boundary terms of the form $\gamma_1\gamma_{2N}$ while computing the properties of the system with periodic boundary conditions.

\section{Bulk single particle channel}
\label{sec:pbc-spectrum}

In this section, we derive the bulk eigenvalue spectrum of the single-particle channel and obtain the conditions for $0$ and $\pi$ gaps. The momentum space representation of the channel is then used to compute the winding numbers $\nu_0$ and $\nu_\pi$ characterizing the topological phases of the system. The eigenvalue problem for the many-body channel is discussed in Sec.~\ref{sec:effective-model}.
\subsection{Periodic boundary spectrum}
We define the single-particle channel $\Sigma^\dagger$ as the map that transforms the fermion linear operators $\gamma_j$ under the action of the full quantum channel $\mathcal{E}^\dagger$. Specifically, $\Sigma^\dagger$ is $2N\times 2N$ size matrix, with its elements given by 
\eq{\Sigma^\dagger_{mn} := \frac{1}{2^N}\tr{\left(\gamma_m \mathcal{E}^\dagger [\gamma_n]\right)}.}
To make the sublattice symmetry of the quantum channel evident, we denote the Majorana operators as states 
\eq{\frac{1}{\sqrt{2^N}}\gamma_{2j-1}\longleftrightarrow |j,A\sket \qquad\text{and}\qquad \frac{1}{\sqrt{2^N}}\gamma_{2j}\longleftrightarrow |j,B\sket , \qquad j = 1,2,\ldots N.}
Here, $A$ and $B$ represent two sublattices and $j$ labels the unit cell index. The inner product for these new basis states is defined in terms of the Hilbert-Schmidt product as 
\eq{\sbra j, B |j', B\sket := \frac{1}{2^N}\tr{(\gamma_{2j}\gamma_{2j'})} =\delta_{j,j'} .} 
In terms of this redefined basis states, the model discussed in the main text is a quantum channel acting on $N$ unit cells. The odd layers of the channel ($xx$) comprise inter-cell Kraus gates, and the even layers ($z$) comprise intra-cell Kraus gates. Using the translation invariance of the model with periodic boundary conditions and a two-site unit cell, we define momentum-space states as 
\eq{\label{eq:fourier-kets}|k,A\sket  = \frac{1}{\sqrt{N}}\sum_{j=1}^N e^{ikj}|j,A\sket \ \ ,\qquad  |k,B\sket  = \frac{1}{\sqrt{N}}\sum_{j=1}^N e^{ikj}|j,B\sket.}

\begin{figure}
\centering
    \includegraphics[]{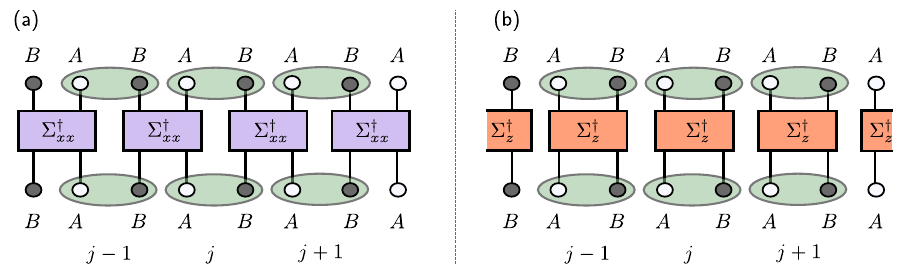}   
    \caption{Two layers of single particle channel:(a) $\Sigma^\dagger_{xx}$ layer that couples Majorana operators located on different physical sites $j$ and $j+1$ (Ising term). (b) $\Sigma^\dagger_z$ layer that couples the Majorana operators on the same physical site $j$ (transverse field term).} 
    \label{fig:channel-layers} 
\end{figure}

The intercell terms are shown in Fig.~\ref{fig:channel-layers}(a). The corresponding single-particle channel is given by 
\eq{\label{eq:sigma-xx-pos}\eqsp{\Sigma_{xx}^\dagger = r_{xx} \sum_{j=1}^N & \bigg(\cos{\theta_{xx}} |j,A\sket\sbra j,A| - \sin{\theta_{xx}}|j-1,B\sket \sbra j,A| \\
&+ \sin{\theta_{xx}}|j+1,A\sket \sbra j,B| + \cos{\theta_{xx}}|j,B\sket\sbra j,B| \ \bigg). }}

We note that the periodic boundary condition implies $N+1\equiv 1$. Using the Fourier transform defined in Eq.~\eqref{eq:fourier-kets}, we obtain the momentum space representation of the inter-cell channel as
\eq{\label{eq:sigma-xx-k}\Sigma^\dagger_{xx} = r_{xx}\sum_k \begin{pmatrix}
    \cos{\theta_{xx}} & e^{-ik}\sin{\theta_{xx}} \\
    -e^{ik}\sin{\theta_{xx}} & \cos{\theta_{xx}}
\end{pmatrix} \ |k\sket \sbra k|. }
Here the $2\times 2$ matrix acts on the sublattice space $\{|k,A\sket,|k,B\sket\}$. Similarly, the action of the intra-cell Kraus gates in the even layer (see Fig.~\ref{fig:channel-layers}(b)) is given by 
\eq{\label{eq:sigma-z-pos}\eqsp{\Sigma_{z}^\dagger = r_z \sum_{j=1}^N & \bigg(\cos{\theta_{z}} |j,A\sket\sbra j,A| + \sin{\theta_{z}}|j,B\sket \sbra j,A| \\
&- \sin{\theta_{z}}|j,A\sket \sbra j,B| + \cos{\theta_{z}}|j,B\sket\sbra j,B| \ \bigg). }}
The corresponding momentum space matrix is obtained as 
\eq{\label{eq:sigma-z-k}\Sigma^\dagger_{z} = r_z\sum_k \begin{pmatrix}
    \cos{\theta_{z}} & -\sin{\theta_{z}} \\
    \sin{\theta_{z}} & \cos{\theta_{z}}
\end{pmatrix} \ |k\sket \sbra k|. }
Combining the action of the Kraus gates from even and odd layers in Eqs.~\eqref{eq:sigma-xx-k} and \eqref{eq:sigma-z-k}, we obtain the full single-particle channel as 
\eq{\Sigma^\dagger = \Sigma_{z}^\dagger \Sigma_{xx}^\dagger = r_{xx}r_z\sum_k \begin{pmatrix}
    f(k) & -g^*(k)\\
    g(k) & f^*(k)
\end{pmatrix}|k\sket\sbra k|,}
Here the momentum-space coefficients are given by $f(k) = \cos{\theta_{xx}}\cos{\theta_{z}} + e^{ik}\sin{\theta_{xx}}\sin{\theta_z}$ and $g(k) = \cos{\theta_{xx}}\sin{\theta_{z}} - e^{ik}\sin{\theta_{xx}}\cos{\theta_z}$. From this expression, the eigenvalues of $\Sigma(k)^\dagger$ can be obtained as 
\eq{\label{eq:pbc-spectrum}\lambda_{\pm}(k) = r_{xx}r_z\left(\text{Re}[f(k)] \pm i \sqrt{1 - (\text{Re}[f(k)])^2}\right),}
where we used the relation $|f(k)|^2+|g(k)|^2=1$. Meaning, the quantum channel $\Sigma(k)^\dagger$ of a system with periodic boundary conditions is given by a unitary matrix rescaled by the dissipation strength $r_{xx}r_z$. The eigenvalues $\lambda(k)$ lie on a ring of radius $r_{xx}r_z$ in the complex plane. 

The bulk gap closes when $\text{Re}[f(k)]=\pm 1$, leading to two distinct types of gap closures. When $\theta_{xx}=\theta_{z}$, we obtain $\text{Re}[f(k)]=+1$ gapless point with a real eigenvalue $\lambda = r_{xx}r_z > 0$. Borrowing the terminology from the unitary setting, we call this gap near $\text{arg}{\lambda}=0$ point a zero-gap. On the other hand, $\theta_{xx}=\pi-\theta_{z}$ results in $\text{Re}[f(k)]=-1$ leading to closing of gap on negative real axis near $\lambda=-r_{xx}r_z<0$. We call this a $\pi$-gap. Next, we show that the $0$ and $\pi$ gaps are protected by chiral symmetry.

\subsection{Chiral symmetry}

In this section, we identify the chiral structure of the quantum channel arising from the sublattice symmetry of the underlying couplings. We use this to compute the winding number in four gapped phases of the model.

The action of the chiral symmetry on the single-site Majorana operators is given by 
\eq{\Gamma = \sum_j \left(|j,A\sket \sbra j,A| - |j,B\sket\sbra j,B|\right),}
which corresponds to a sublattice symmetry operator. This is a unitary operator obeying $\Gamma^2=\Gamma^\dagger\Gamma=1$. In periodically driven closed systems, a chiral-symmetric Floquet unitary with period $T$ obeys $\Gamma U(\tau,\tau+T) \Gamma = U^\dagger(\tau,\tau+T)$, where $\tau$ is the chiral-symmetric time. The reference time $\tau$ needs to be chosen to make this symmetry evident. For a binary drive, this can be achieved by choosing $\tau$ to be the midpoint of one of the drive cycles. 

Following similar logic, we decompose each layer of the quantum channel in a symmetric manner. Specifically, we look for half evolution channel $\sqrt{\mathcal{E}^\dagger}$ for each layer such that $\sqrt{\mathcal{E}^\dagger}.\sqrt{\mathcal{E}^\dagger} = \mathcal{E}^\dagger$. The existence of a ``square root" channel is not guaranteed for arbitrary quantum channels. However, the specific example of the Ising quantum channel can be decomposed into two identical steps. Each of these steps apply rotation by half-angle $\theta_{xx}/2$ and dephase with strength\footnote{Equivalently, according to the definition $r_{xx}=1-2p_{xx}$, the $\sqrt{\mathcal{E}}$ channel applies dephasing gates with probability $\frac{1-\sqrt{1-2p_{xx}}}{2}$ } $\sqrt{r_{xx}}$. Together they generate the full evolution of the $xx$ layer as 
\eq{\mathcal{E}^\dagger(r_{xx},\theta_{xx}) = \mathcal{E}^\dagger(\sqrt{r_{xx}},\theta_{xx}/2)  \mathcal{E}^\dagger(\sqrt{r_{xx}},\theta_{xx}/2) .}
Combining this with the $z$ layer, we obtain the shifted version of the single-particle Floquet evolution operator as 
\eq{\label{eq:sigma-c-definition}\Sigma^\dagger_C(k) = \sqrt{\Sigma^\dagger_{xx}(k)} \ \Sigma^\dagger_{z}(k) \ \sqrt{\Sigma^\dagger_{xx}(k)}.}
Replacing $\theta_{xx}, r_{xx}$ by $\theta_{xx}/2$ and $\sqrt{r_{xx}}$, we obtain
\eq{\Sigma^\dagger_C(k) = r_{xx}r_z\begin{pmatrix}
    u(k) & -v^*(k) \\
    v(k) & u(k)
\end{pmatrix}.}
Here $u(k)=\cos{\theta_{xx}}\cos{\theta_{z}} + \cos{k}\sin{\theta_{xx}}\sin{\theta_{z}}$ and $v(k) = e^{ik}(\cos{\theta_{xx}}\sin{\theta_z}\cos{k} - \sin{\theta_{xx}}\cos{\theta_z} - i\sin{k}\sin{\theta_z} )$. Using momentum-space representation of the sublattice operator $\Gamma = \begin{pmatrix}
    1 & 0 \\
    0 & -1
\end{pmatrix}$, we see that the shifted channel obeys the chiral symmetry condition
\eq{\Gamma  \Sigma_C  \Gamma = \Sigma_C^\dagger .}

Having identified the chiral symmetric drive $\Sigma_C^\dagger$, we adopt the method from Ref.~\cite{cardosoMitra2025gaplessTopology} to compute its topological gap invariants. We begin by decomposing the full Floquet period in terms of two half-period drives as $\Sigma^\dagger_C:= G^\dagger F^\dagger$ where 
\eq{F^\dagger = \sqrt{\Sigma^\dagger_{z}} \ \sqrt{\Sigma^\dagger_{xx}}, \quad  \text{and} \quad G^\dagger = \sqrt{\Sigma^\dagger_{xx}} \ \sqrt{\Sigma^\dagger_{z}}.}
The two components are related by the chiral symmetry operator as $G^\dagger = \Gamma F \Gamma$. Using Eq.~\eqref{eq:sigma-xx-k} and ~\eqref{eq:sigma-z-k}, we obtain
\eq{F^\dagger(k) = \sqrt{r_{xx}r_z} \begin{pmatrix}
    \zeta(k) & -\eta^*(k)\\
    \eta(k) & \zeta ^*(k)
\end{pmatrix},}
where the diagonal and the off-diagonal entries of the matrix are given by 
\eq{\zeta(k) = \cos{\frac{\theta_{xx}}{2}}\cos{\frac{\theta_{z}}{2}} + e^{ik}\sin{\frac{\theta_{xx}}{2}}\sin{\frac{\theta_{z}}{2}}, \qquad \eta(k) = \cos{\frac{\theta_{xx}}{2}}\sin{\frac{\theta_{z}}{2}} - e^{ik}\sin{\frac{\theta_{xx}}{2}}\cos{\frac{\theta_{z}}{2}}. }
The coefficients obey $|\eta(k)|^2+|\zeta(k)|^2=1$, meaning $F(k)/\sqrt{r_{xx}r_z} $ is an $SU(2)$ matrix. This reproduces Eq.~\eqref{eq:main-ff} from the main text.

%channel gap in terms of the F parameters

Next, we analyze the topology of the full-period chiral Floquet evolution in terms of $F(k)$. To this end, we identify the gap conditions in terms of parameters in $F(k)$. The channels $\Sigma^\dagger$ and $\Sigma^\dagger_C$ have the same eigenvalues $\lambda$ since they are related by a similarity transformation. As discussed in Eq.~\eqref{eq:pbc-spectrum}, the eigenvalues $\lambda$ lie on a circle. The zero ($\pi$) gap of this circular spectrum corresponds to $\det{(\Sigma^\dagger_C \mp r_{xx} r_z \mathbb{I})}\neq 0 .$ Using the definitions of $\Sigma^\dagger_C$ in terms of $F$, the gap condition can be equivalently written as 
\eq{\det{(\Gamma F \Gamma F^\dagger \mp \Gamma F F^\dagger \Gamma)}\neq 0.}
Here, we have used $\Gamma^2=\mathbb{I}$ and $F F^\dagger = r_{xx}r_z\mathbb{I}$. We note that $\Gamma=\Gamma^\dagger$ is a unitary matrix and $\det{F}$ is non-vanishing for $r_{xx},r_z\neq0$. As a result, the gap conditions for the quantum channel are given by
\eq{\label{eq:gap-eta-zeta}\eqsp{\text{zero gap } \ \ &\rightarrow \ \det{([F,\Gamma])} \propto |\eta|^2 \neq 0  \ ,\\
\pi-\text{gap } \ \ &\rightarrow \ \det{(\{F,\Gamma\})} \propto |\zeta|^2 \neq 0.}}
These expressions provide the condition for the presence of a gap in the full Floquet channel $\Sigma^\dagger$ in terms of the parameters in $F$. It is straightforward to verify that the conditions in Eq.~\eqref{eq:gap-eta-zeta} are equivalent to $\theta_{xx}=\theta_z$ (zero gap) and $\theta_{xx}=\pi-\theta_z$ ($\pi$-gap) derived earlier.

\subsection{Winding numbers}

The topological invariants can now be defined in terms of the winding of $F$ around the respective gap-closing points \cite{cardosoMitra2025gaplessTopology}. Specifically, the zero and $\pi$ invariants are respectively given by 
\eq{\nu_0 = \frac{1}{2\pi}\int d(\arg{\eta}) , \qquad \nu_\pi = \frac{1}{2\pi}\int d (\arg{\zeta}). }
We analytically continue $\eta(k),\zeta(k)$ to complex variables as $\eta(z),\zeta(z)$ by defining $z:=e^{ik}\in\mathbb{C}$. The invariants are then given in terms of the contour integrals as 
\eq{\label{eq:winding}  \nu_0 = \frac{1}{2\pi i}\oint_{|z|=1} dz \frac{\eta'(z)}{\eta(z)}, \qquad \nu_\pi = \frac{1}{2\pi i}\oint_{|z|=1} dz \frac{\zeta'(z)}{\zeta(z)}. }
Using the Cauchy integral formula,  $\nu_0 (\nu_\pi)$ is equal to the number of zeros minus the number of poles of $\eta (\zeta)$ inside $|z|\le 1$. As a result, the topological phases are characterized by a $\mathbb{Z}\times\mathbb{Z}$ invariant.

We note that the winding numbers are independent of the dissipation strengths $r_{xx},r_z$ and only depend on the unitary angles $\theta_{xx}, \theta_{z}$. Both $\eta,\zeta$ remain finite inside the unit disk in the complex plane. So the number of poles inside the contour is always zero in this case. We begin with the $\nu_0$ topological invariant. The zeros of $\eta(z)$ are given by  $|z_0| = \tan{\frac{\theta_z}{2}}/\tan{\frac{\theta_{xx}}{2}}$. As discussed in Sec.~\ref{sec:channel}, $0\le \theta_{xx},\theta_{z}\le \pi$. For these parameters, a unique solution $|z_0|$ lies inside the contour if $\theta_{xx}>\theta_{z}$. As a result, we obtain the value of $\nu_0$ for the gapped channel as 
\eq{\label{eq:nu0}\nu_0 = \begin{cases}
    0 , \ &\text{if} \ \theta_{xx}<\theta_{z} \\
    1 , \ &\text{if} \ \theta_{xx}>\theta_{z}
\end{cases} \ \qquad \theta_{xx},\theta_{z} \in [0,\pi] .}
Similarly, the zeros of $\zeta(z)$ are given by $|z_\pi| = \left[\cot{(\theta_{xx}/2)} \cot{(\theta_{z}/2)}\right]$. It lies inside the integration contour if $\theta_{xx}>\pi-\theta_{z}$. As a result, the winding invariant $\nu_\pi$ is given by
\eq{\label{eq:nuPi}\nu_\pi = \begin{cases}
    0 , \ &\text{if} \ \theta_{xx}<\pi-\theta_{z} \\
    1 , \ &\text{if} \ \theta_{xx}>\pi-\theta_{z}
\end{cases} \ \qquad \theta_{xx},\theta_{z} \in [0,\pi] .}

We summarize these results in Fig.~2(a) in the main text, where four phases of the quantum channel are characterized by the values of $(\nu_0,\nu_\pi)$. Each of these gapped phases is separated by zero-gap and $\pi$-gap closing lines at $\theta_{z}=\theta_{xx}$ and $\theta_{xx}=\pi-\theta_{z}$, respectively. Since we have restricted to nearest-neighbor interactions, the quantum Ising channel only realizes $\nu_0,\nu_\pi \in \{0, 1\}$; higher integer winding invariants can be realized by considering, e.g., next-nearest unit-cell couplings (see Sec.~\ref{sec:nnnmodel}).

\section{Topological edge modes}
\label{sec:edge-modes}
In this section, we obtain the analytical expressions of the localized edge modes in the model with open boundary conditions. We confirm that the number of topologically protected edge modes is equal to the bulk winding numbers obtained in Sec.~\ref{sec:pbc-spectrum}.

\subsection{Open boundary spectrum}

We begin by explicitly writing down the action of the open-boundary channel on single-site Majorana operators. Using Eq.~\eqref{eq:p-theta-action} (also see Eqs.~\eqref{eq:sigma-xx-pos} and ~\eqref{eq:sigma-z-pos}) we obtain,

\eq{\Sigma^\dagger_{\text{OBC}}  =  r_{z}r_{xx}\times \begin{pmatrix}
    c_z & -s_z & & & \\
     s_z & c_z & & & \\
     & & c_z & -s_z  & \\
     & & s_z & c_z & \\
     & & &  & &\ddots\\
     & & &  & & & c_z & -s_z\\
     & & &  & & & s_z & c_z 
\end{pmatrix} \begin{pmatrix}
    1/r_{xx} &  &  &   \\
     & c_{xx} & -s_{xx} & & & \\
     & s_{xx} & c_{xx} & & & \\
     & & & c_{xx} & -s_{xx}  & \\
     & & & s_{xx} & c_{xx} & \\
     & & & &  & &\ddots\\
     & & & &  & & & 1/r_{xx}
\end{pmatrix}.}
Here we have used a shorthand notation $s_{z}=\sin{\theta_z}, c_{z}:=\cos{\theta_z}$ (and similarly for $\theta_{xx}$) for brevity. The matrices are written in terms of their action on Majorana linear operators $\{\gamma_1,\gamma_2,\ldots, \gamma_{2N}\}$ in a system with open boundaries. Notice that the $\theta_{xx}$ couplings near the boundaries differ from the bulk due to the absence of Kraus operators coupling $\gamma_1$ directly to $\gamma_{2N}$. Multiplying these matrices together, we obtain
\eq{\label{eq:sigma-obc} \Sigma^\dagger_{\text{OBC}}  = r_zr_{xx}\times
\begin{pmatrix}
c_{z}/r_{xx} & -c_{xx}s_{z} & s_{xx}s_{z} & 0 & 0 & 0 & \cdots \\
s_{z}/r_{xx} & c_{xx}c_{z} & -s_{xx}c_{z} & 0 & 0 & 0 & \cdots \\
0 & s_{xx}c_{z} & c_{xx}c_{z} & -c_{xx}s_{z} & s_{xx}s_{z} & 0 & \cdots \\
0 & s_{xx}s_{z} & c_{xx}s_{z} & c_{xx}c_{z} & -s_{xx}c_{z} & 0 & \cdots \\
0 & 0 & 0 & s_{xx}c_{z} & c_{xx}c_{z} & -c_{xx}s_{z} & \ddots \\
0 & 0 & 0 & s_{xx}s_{z} & c_{xx}s_{z} & c_{xx}c_{z} & \ddots \\
\vdots & \vdots & \vdots & \ddots & \ddots & \ddots & \ddots
\end{pmatrix}}
The matrix has a five-diagonal structure, where a $4\times 2$ block repeats with a shift of two rows after every two columns. 

We look for the eigenvectors of the semi-infinite matrix in Eq.~\eqref{eq:sigma-obc} that are exponentially localized near the left boundary of the system. Specifically, we propose an ansatz of the form
\eq{\label{eq:analy-ansatz} \hat{\Psi}_\kappa = \sum_{j=1} \delta_\kappa^{j-1}(\hat{\gamma}_{2j-1} + \beta_\kappa \hat{\gamma}_{2j} )\ ,  }
which obeys an eigenvalue equation
\eq{\label{eq:obc-eval-eq}\Sigma^\dagger_{\text{OBC}} \Psi_\kappa = r_{xx}r_z \kappa \Psi_\kappa , \qquad \text{where   }\quad r_{xx}r_z \kappa:=\lambda_{\text{edge}} . }
As discussed in Sec.~\ref{sec:pbc-spectrum}, the chiral symmetry of the quantum channel does not fix the modulus of the eigenvalue of the symmetry-protected edge mode. Hence, $\kappa$ is also an unknown parameter in this equation along with the localization factor $\delta$ and relative sublattice ratio $\beta$. To make the boundary dissipation more evident, we have explicitly pulled out the overall bulk dissipation factor $r_{xx}r_z$ in the definition of the eigenvalue $\lambda_{\mathrm{edge}}$. The localized ansatz represents a physically valid solution only if it remains normalizable in a semi-infinite chain, requiring $|\delta_\kappa|<1$.

We begin with two linear equations defined in terms of the first and the second row of the matrix in Eq.~\eqref{eq:sigma-obc} along with Eq.~\eqref{eq:obc-eval-eq}. Solving for $\beta$ and $\delta$ we obtain their expressions as 
\eq{\label{eq:analytic-beta-delta}\eqsp{\beta_{\kappa} &= \frac{1-\kappa r_{xx}\cos{\theta_z}  }{\kappa r_{xx}\sin{\theta_{z}}}, \\
 \delta_{\kappa} &= \frac{\kappa^2 r_{xx} - \kappa \cos{\theta_z}(1+r_{xx} \cos{\theta_{xx}}) + \cos{\theta_{xx}}}{r_{xx}\kappa \sin{\theta_z}\sin{\theta_{xx}}},}}
where $\kappa$ is the eigenvalue in Eq.~\eqref{eq:obc-eval-eq} yet to be determined. From Eq.~\eqref{eq:sigma-obc}, the repeated structure of the five-diagonal matrix leads to only one additional constraint on the eigenvalues given by
\eq{\label{eq:kappa-quad}\frac{\mathfrak{p}_2(\kappa)}{\kappa r_{xx}^2\sin{\theta_{xx}}\tan{\theta_z}}=\frac{ \kappa^2 r_{xx} (r_{xx} \cos{\theta_{xx}} - 1) + \kappa \cos{\theta_z}(1-r_{xx}^2) + (r_{xx}-\cos{\theta_{xx}}) }{\kappa \  r_{xx}^2\sin{\theta_{xx}}\tan{\theta_z}}\ =\ 0\ .}
The two solutions to this quadratic equation are given by 
\eq{\label{eq:analytic-kappa}\kappa_{\pm} = \frac{\cos{\theta_z}(1-r_{xx}^2) \pm \sqrt{\cos^2{\theta_z}(1-r_{xx}^2)^2 + 4 r_{xx}(1-r_{xx}\cos{\theta_{xx}})(r_{xx}-\cos{\theta_{xx}})}}{2 r_{xx}(1-r_{xx}\cos{\theta_{xx}})}.}
Substituting $\kappa^2$ from Eq.~\eqref{eq:kappa-quad}, we can further simplify the localization factors (see Eq.~\eqref{eq:analytic-beta-delta}) of the corresponding eigenmodes as 
\eq{\label{eq:delta_pm}\delta_{\pm} =  \frac{\sin{\theta_{xx}}}{\kappa_{\pm}\sin{\theta_z}}\left(\frac{1 - r_{xx}\kappa_{\pm}\cos{\theta_z}}{1-r_{xx}\cos{\theta_{xx}}}\right).}
Having obtained the expression for the edge modes of the open boundary channel, we now show that they obey the normalizability condition $|\delta_{\kappa}|<1$ whenever the respective bulk winding numbers are non-zero. 

As discussed in Sec.~\ref{sec:pbc-spectrum}, the chiral symmetry protected eigenmodes must have real eigenvalues. We begin by showing that the eigenvalues of the edge modes obtained above are real whenever either of the $\nu_0$ or $\nu_\pi$ winding numbers is non-zero. We restate the conditions for the non-zero winding number derived in Eqs.~\eqref{eq:nu0} and ~\eqref{eq:nuPi} in a more suggestive manner as
\eq{\label{eq:winding-trig}\nu_{0/\pi}=1 \Longleftrightarrow \cos{\theta_{xx}}<\pm \cos{\theta_z} \Longleftrightarrow \left|\frac{\sin{\theta_{xx}}}{\pm\sin{\theta_z}}\left(\frac{1 \mp\cos{\theta_z}}{1-\cos{\theta_{xx}}}\right)\right|<1.}
These trigonometric inequalities define the subset of $\theta_{xx},\theta_z\in[0,\pi]$ for which we need to establish the existence of the normalizable edge modes with real eigenvalues. Let us consider the discriminant of the eigenvalue in Eq.~\eqref{eq:analytic-kappa}
\eq{D(\cos{\theta_{xx}})= \cos^2{\theta_z}(1-r_{xx}^2)^2 + 4 r_{xx}(1-r_{xx}\cos{\theta_{xx}})(r_{xx}-\cos{\theta_{xx}}). }
This is a convex quadratic function of $\cos{\theta_{xx}}$ with its minima at $\cos{\theta_{xx}}=\frac{1+r_{xx}^2}{2 r_{xx}}\ge 1$, outside the valid values for $\cos{\theta_{xx}}$. As a result, $D(\cos{\theta_{xx}})$ is monotonically decreasing function. Evaluating the discriminant at the boundary of the domain defined in Eq.~\eqref{eq:winding-trig}, we obtain
\eq{D(\cos{\theta_{xx}=\cos{\theta_z}}) = (\cos{\theta_{xx}}(1+r_{xx}^2) - 2 r_{xx})^2 \geq 0. }
Next, the remaining boundary corresponding to $\cos{\theta_{xx}}=-1$ leads to $D = 4r_{xx}(1 + r_{xx})^2 + (1 - r_{xx}^2)^2 \cos^2{\theta_z}\ge 0$. Since $D$ is a monotonic function taking non-negative values on the boundaries of the domain, we conclude that it should be non-negative for all parameters inside the domain. In summary, we have shown that the edge modes have strictly real eigenvalues when either of the bulk winding invariants is non-vanishing.

Next, we show that the localization factors obey the $|\delta_\pm|<1$ normalizability condition whenever the winding numbers $\nu_{0,\pi}\neq 0$, thereby establishing the bulk-boundary correspondence. In order to satisfy this condition, we need to show that $\kappa$ in the denominator of Eq.~\eqref{eq:delta_pm} does not become arbitrarily small. The eigenvalue $\lambda_{\text{edge}} = r_{xx}r_{z}\kappa$ quantifies the dissipative suppression of the eigenmode $\Psi$ localized near the boundary after one Floquet period, with a smaller value $|\lambda_{\text{edge}}|$ representing a larger suppression. From Eq.~\eqref{eq:sigma-obc}, we see that the operators in the bulk are suppressed by $r_{xx}r_z$ due to dissipation from both $xx$ and $z$ channels. Whereas the leading-order suppression of an edge operator is only $\propto r_z$ since $\gamma_1$ is not acted on by the $xx$ channel. As a result, we expect that $|\lambda_{\text{edge}}|\geq r_{xx}r_z$, leading to $|\kappa|\geq 1$. 

To make this heuristic claim precise, we first observe that $\mathfrak{p}_2(\kappa=\pm1) = (1-r_{xx}^2)(\pm \cos{\theta_z} - \cos{\theta_{xx}})$. Using the condition for non-trivial winding from Eq.~\eqref{eq:winding-trig}, we obtain
\eq{\mathfrak{p}_2(\kappa=\pm1) \geq 0  \qquad \text{if} \quad \nu_{0/\pi}=1. }
Notice that $\mathfrak{p}_2$ is a concave quadratic function of $\kappa$. So the above condition implies that the roots $\kappa_\pm$ must lie on opposite sides of $\pm 1$ if $\nu_{0/\pi}=1$. Combining this result with Eq.~\eqref{eq:analytic-kappa}, we obtain the desired bound
\eq{\kappa_+ \geq \pm 1 \geq \kappa_- , \ \ \text{if} \ \ \nu_{0/\pi}=1\quad \Longrightarrow \quad |\kappa_{\pm}|\geq1\  \text{and} \ \mathtt{sign}(\kappa_{\pm})=\pm1\ \ ,  \text{if} \ \   \nu_{0/\pi}=1.} It remains to show that $|\delta_\pm|<1$. Eliminating $\beta$ between the third and fourth rows of Eq.~\eqref{eq:sigma-obc} gives
\eq{\label{eq:bulk-dispersion}\kappa+\frac{1}{\kappa} = 2\cos{\theta_{xx}}\cos{\theta_z} + \sin{\theta_{xx}}\sin{\theta_z}\left(\delta+\frac{1}{\delta}\right),}
which at $r_{xx}=1$ is satisfied by $\kappa=\pm 1$ and $|\delta|=A$, where $A$ denotes the quantity inside the modulus in Eq.~\eqref{eq:winding-trig}. For $\nu_0=1$ and $r_{xx}<1$ we have $\kappa_+>1$, hence $\kappa_+ + 1/\kappa_+>2$ and $\delta_+ + 1/\delta_+ > A + 1/A > 2$. Thus $\delta_+$ is real, positive, and never equal to $1$. Since it is continuous in $r_{xx}$ and equals $A<1$ at $r_{xx}=1$, it stays below $1$, and then
\eq{|\delta_\pm| \le A < 1.}
The case $\nu_\pi=1$ follows in the same way with $\kappa_-<-1$ and $\delta_-<0$.

To summarize, we have shown that if the bulk winding number $\nu_0(\nu_\pi)$ is equal to 1, there exists a normalizable edge mode $\Psi_{\lambda_\pm}$ exponentially localized near the boundary of a semi-infinite chain with its eigenvalue $\lambda_\pm:=r_{xx}r_z\kappa_{\pm}$ on the positive (negative) real axis.

%%%%%%%%%%%%%%%%%%%%%%%%%%
\begin{figure}
    \centering
    \includegraphics[width=0.8\textwidth]{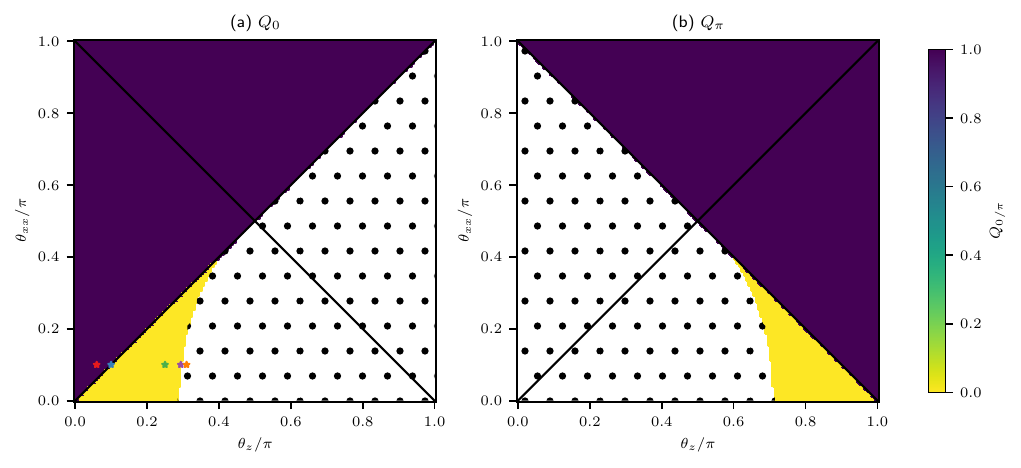}
    \caption{Topological edge charge in a semi-infinite system: The colorplot shows the total topological charge (see Eq.~\eqref{eq:chiral-charge}) of the edge modes localized near the boundary of the system. The results are shown for the eigenmodes with eigenvalues lying on the real axis inside the  (a) zero gap (i.e., $\text{Re}(\lambda)>0$) and (b) $\pi$ gap (i.e., $\text{Re}(\lambda)<0$). The charge is computed using the analytical expressions for the edge modes obtained in Eq.~\eqref{eq:chiral-wavefunction}. The dotted white region of the parameter space does not have any edge modes with real eigenvalues. Comparing the edge charge with the phase diagram of the bulk winding number shown in Fig.2 in the main text, we verify the bulk-boundary correspondence. The colored star-shaped symbols in panel (a) indicate the data points for which the detailed spectrum is shown in Fig.~\ref{fig:edgemode-transition}.
    }
    \label{fig:charge-colorplot}
\end{figure}
%%%%%%%%%%%%%%%%%%%%%%%%%

\subsection{Edge modes in the chiral channel}
In the main text, we compute the topological charge of the edge mode of the chiral symmetric channel $\Sigma^\dagger_C$. From Eq.~\eqref{eq:sigma-c-definition}, we obtain
\eq{\Sigma^\dagger = (\sqrt{\Sigma_{xx}^\dagger})^{-1}\Sigma_C^\dagger \sqrt{\Sigma_{xx}^\dagger}.}
The desired edge mode of this channel can then be obtained by applying the corresponding unitary transformation on the edge mode $\Psi_\lambda$ as
\eq{\eqsp{\Psi^C_{\lambda} = \sqrt{\Sigma_{xx}^\dagger}\Psi_{\lambda} = \gamma_1 &+ \sqrt{r_{xx}}(\beta\cos{\frac{\theta_{xx}}{2}} - \delta\sin{\frac{\theta_{xx}}{2}})\sum_{j=1}\delta^{j-1}\gamma_{2j} \\ 
&+ \sqrt{r_{xx}}(\beta\sin{\frac{\theta_{xx}}{2}} +\delta\cos{\frac{\theta_{xx}}{2}})\sum_{j=1}\delta^{j-1}\gamma_{2j+1} .}}
Simplifying this further by substituting the solutions obtained in Eqs.~\eqref{eq:analytic-beta-delta},\eqref{eq:analytic-kappa} and rescaling the constant of proportionality, we obtain
\eq{\label{eq:chiral-wavefunction}\Psi^C_{\pm} = \sin{\theta_{xx}} \gamma_1 - \frac{1}{\sqrt{r_{xx}}}\sum_{j=1}\ \delta_{\pm}^j \ \left[ (1-r_{xx})\cos{\frac{\theta_{xx}}{2}} \gamma_{2j} \ + \ (1+r_{xx})\sin{\frac{\theta_{xx}}{2}} \gamma_{2j+1} \right] .}
For generic values of dissipation strengths $r_{xx}$, the eigenmode of the chiral channel is supported on both sublattices. When $r_{xx}=1$, we recover the closed system result, where the chiral eigenmode is entirely concentrated on the $\gamma_{2j+1}$ operators (i.e., sublattice A here).

To identify the pair of edge modes that can be coupled by the chiral symmetric terms, we define the total charge (Eq.~\eqref{eq:main-charge} in the main text) on the edge as 
\eq{\label{eq:chiral-charge} Q_{0/\pi} = \sum_{\lambda \in \Lambda_{0/\pi}} \mathtt{sign}\left[\tr{\left(\Psi^C_\lambda\,\Gamma[\Psi^C_\lambda]\right)}\right], \quad \text{where} \ \ \Lambda_{0/\pi} \equiv \left\{\lambda: \lambda\in\mathbb{R},\mathtt{sign}(\lambda)=\pm1,\ |\delta(\Psi_\lambda)|<1\right\}.}
Here $\Lambda_{0/\pi}$ represents the set of localized eigenmodes whose eigenvalues are located on the positive/negative real axis. In the main text Fig.~(2), we show these values obey the bulk-boundary correspondence $Q^{L}_{0}=\nu_0, Q^{L}_{\pi}=\nu_\pi$ , where the label $L$ represents the semi-infinite chain terminated at the left boundary. In the supplementary Fig.~\ref{fig:charge-colorplot}, we show that this equivalence holds throughout the phase diagram.

%%%%%%%%%%%%%%%%%%%%%%%%%%
\begin{figure*}
    \centering
    \includegraphics[width=\textwidth]{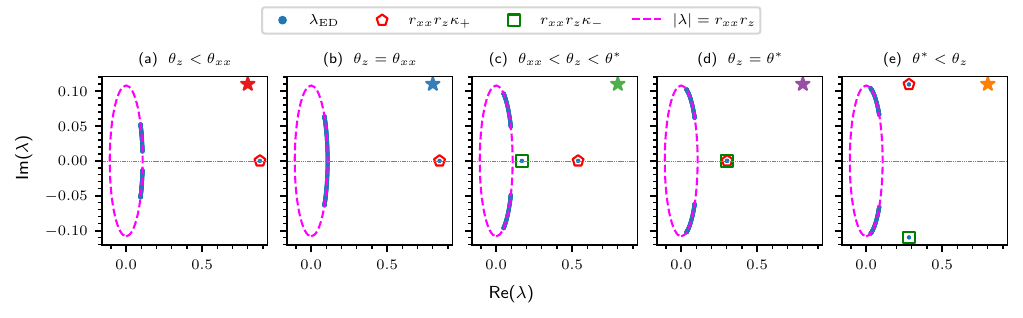}
    \caption{Trivial edge modes: The eigenvalue $\lambda$ (blue dots) evaluated using exact diagonalization of $\Sigma_{OBC}^\dagger$ are shown in the complex plane. The data is shown for $2N=200,r_{xx}=0.12,r_z=0.9$ and fixed value of $\theta_{xx}=0.1\pi$. The transition on the edge of the system is analyzed by varying the value of $\theta_z$ along the horizontal line in the phase diagram (see markers shown in Fig.~\ref{fig:charge-colorplot}). (a) $\theta_z=0.06\pi$: 0-mode phase with one localized eigenmode on each edge. (b) $\theta_z=0.1\pi$: The 0-gap in the bulk closes, leading to a gapless phase. (c) $\theta_z=0.25\pi$: The bulk of the system is gapped. Two localized edge modes with opposite charge are present near either endpoint of the system. (d) $\theta_z=0.2939144\pi\approx \theta^*$: Exceptional point transition, where the $\lambda_\pm$ are degenerate and have identical eigenvectors. (e)$\theta_z=0.31\pi$: Complex conjugate eigenvalue pairs. The real eigenvalues in all panels are doubly degenerate with edge modes localized on both the left and the right endpoints. The splitting between the degenerate eigenvalues is exponentially small in the system size $N$. The open symbols show the analytical result for the eigenvalues obtained in Eq.~\eqref{eq:analytic-kappa}. The bulk dissipation rate (which also corresponds to $\lambda_{PBC}$) is shown using a magenta-colored dashed line. Note that the circular shape of this curve is distorted due to the scaling difference between the X and Y axes.
    }
    \label{fig:edgemode-transition}
\end{figure*}
%%%%%%%%%%%%%%%%%%%%%%%%%

\subsection{Accidental edge modes and exceptional points}
\label{sec:accidental}
In the previous subsection, we showed the existence of charged edge modes whenever the bulk winding invariants $\nu_0,\nu_\pi$ take non-zero values. However, for the Ising quantum channel model introduced here, there are additional edge modes with real eigenvalues that are not captured by the bulk invariants. In the following, we show that these edge modes only appear in the dissipative setting $(r_{xx}<1)$. Furthermore, they are not topologically protected since their eigenvalues can be removed from the real axis by local symmetric perturbations without closing the bulk gap.

Specifically, the localized edge modes with $|\delta_+|<1$ and $|\delta_-|<1$ exist in the topologically trivial part of the phase diagram. Their eigenvalues lie in the same gap on the real axis, i.e $\mathtt{sign}(\lambda_+)=\mathtt{sign}(\lambda_-)$. The edge modes on the positive real axis appear in the region where the discriminant $D(x)>0$ with the additional constraint of $\theta_{xx}<\theta_z$. For $r_{xx}<1$, this region is given by 
\eq{\theta_{xx}<\theta_{z}, \quad \text{and}\quad \cos{\theta_z}>\frac{2}{1-r_{xx}^2}\sqrt{r_{xx}(\cos{\theta_{xx}}-r_{xx})(1-r_{xx}\cos{\theta_{xx}})}. }
The curve bounding this region terminates on the $\theta_z=\theta_{xx}$ line at the point where $\cos{\theta_{xx}}=\frac{2 r_{xx}}{1+r^2_{xx}}$. As a result, these edge modes are only present for the dissipative case when $r_{xx}\neq 1$. Similarly, a pair of localized edge modes (on the same boundary) with negative real eigenvalues are present  in the region bounded by
\eq{\theta_{xx}<\pi-\theta_{z}, \quad \text{and}\quad \cos{\theta_z}<-\frac{2}{1-r_{xx}^2}\sqrt{r_{xx}(\cos{\theta_{xx}}-r_{xx})(1-r_{xx}\cos{\theta_{xx}})}.}

The presence of the edge modes in the phase with trivial winding number appears to contradict the bulk-boundary correspondence. However, we show that these edge modes are accidental and do not carry net charge (see definition in Eq.~\eqref{eq:chiral-charge}). As such, they can be removed by adding chiral-symmetry-preserving terms without closing the bulk gap. In Fig.~\ref{fig:edgemode-transition}, we verify that this is indeed the case by showing that the eigenmodes are lifted off the real axis without closing the bulk gap.

We numerically evaluate the eigenvalue spectrum using exact diagonalization of $\Sigma^\dagger_{OBC}$. Fig.~\ref{fig:edgemode-transition} shows the eigenvalue spectrum at select points (see Fig.~\ref{fig:charge-colorplot} for their location on the phase diagram) as the value of $\theta_z$ is increased. When $\theta_{z}<\theta_{xx}$ (see Fig.~\ref{fig:edgemode-transition}(a)), the winding number $\nu_0=1$ leads to a single localized edge mode. As the value of $\theta_z$ is increased, the bulk gap shrinks. At $\theta_{xx}=\theta_z$, the bulk 0-gap (i.e., the gap around the positive real axis) closes, and the system undergoes a topological transition (see Fig.~\ref{fig:edgemode-transition}(b)). 

For $\theta_z>\theta_{xx}$, the system enters a topologically trivial phase. Near the bulk gap-closing point in the parameter space, the system exhibits two localized eigenmodes on \emph{each} edge as seen in Fig.~\ref{fig:edgemode-transition}(c). The eigenvalues of these edge modes are accurately captured by the analytical expressions derived in Eq.~\eqref{eq:analytic-kappa}. These edge modes carry opposite charge and hence can be removed without breaking the chiral symmetry. However, the chiral symmetry (and also the hermiticity preservation) implies that the complex eigenvalues must appear in complex conjugate pairs. As a result, the eigenmodes can only be removed from the real axis by bringing them together and then lifting them in the imaginary direction (see Fig.~\ref{fig:edgemode-transition}(d)). At $\theta_{z}=\theta^*$, the system undergoes such a transition, where the eigenvalues $\lambda_\pm$ become degenerate. Moreover, the corresponding eigenvectors defined in Eq.~\eqref{eq:analy-ansatz} also coalesce. This inability to find linearly independent eigenvectors spanning the degenerate subspace leads to an exceptional point \cite{ashidaUeda2020NonHermitianReview}. For all such crossings within the topologically trivial phase, we find a finite line of exceptional points for a given value of $r_{xx}<1$.
 
As we further increase $\theta_{z}$, the pair of eigenmodes splits into a complex conjugate pair, as shown in Fig.~\ref{fig:edgemode-transition}(e). A similar picture emerges for $\theta_z>\pi/2$ inside the trivial phase. In this case, the eigenvalues lie in the $\pi$-gap (i.e., on the negative real axis) and undergo a similar sequence of transitions into the $\pi$ phase upon increasing $\theta_z$. Finally, note that for the accidental pairs, both roots satisfy $|\kappa_{\pm}|> 1$ whenever $|\delta_\pm| < 1$; since $\kappa$ is independent of $r_z$, these modes also decay more slowly than bulk modes.

%%%%%%%%%%%%%%%%%%%%%%%%%%
\begin{figure*}
    \centering
    \includegraphics[]{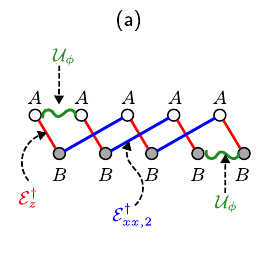}%
    \includegraphics[]{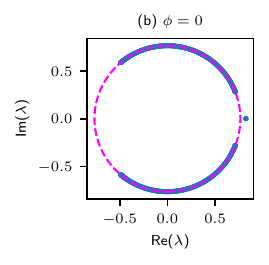}%
    \includegraphics[]{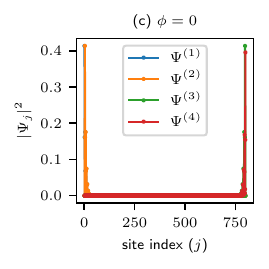}%
    \includegraphics[]{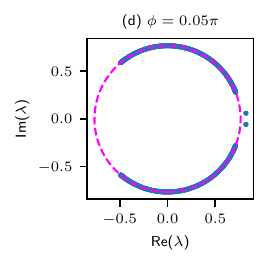}
    \caption{Next-nearest neighbor model: (a) The A and B sublattices are shown using filled and empty symbols, respectively. One Floquet period consists of the following sequence of quantum channels: i) gates joining Majorana operators in next-nearest-neighbor unit cells with parameters ($r_{xx},\theta_{xx}$) shown using blue lines; (ii) gates coupling Majorana operators within the same unit cell with parameters $\theta_z,p_z$, shown using red lines; (iii) boundary unitary gates applying a $\phi$ rotation that breaks the sublattice symmetry, shown using green lines. (b-c) Chiral symmetric: Open boundary eigenvalue spectrum (b) and eigenvector profiles for the real eigenvalues (c) are shown for the chiral symmetric channel with $r_{xx}=0.85,r_z=0.9,\theta_{xx}=0.42\pi,\theta_z=0.3\pi,$ and $\phi=0.$ (d) Chiral symmetry breaking: The eigenvalue spectrum for $\phi=0.05\pi$. The remaining parameters are the same as in (b).  }
    \label{fig:nnn-model}
\end{figure*}
%%%%%%%%%%%%%%%%%%%%%%%%%

\section{Next-nearest neighbor model}
\label{sec:nnnmodel}

In this Section, we present a quantum channel with next-nearest neighbor couplings. The topologically non-trivial phase is characterized by two eigenmodes localized near each edge of the system, realizing the $\nu_0=2$ index. We also illustrate that breaking the chiral symmetry removes the edge modes from the real axis.

The brickwork circuit of Kraus gates is shown in Fig.~\ref{fig:nnn-model}(a). The quantum channel in the first layer acts on Majorana operators located in next-nearest neighbor unit cells. Specifically, the Kraus operators for the individual gates in this layer are given by 
\eq{M^{(0)}_{j} = \sqrt{1-p_{xx}}\exp{(\frac{\theta_{xx}}{2}\gamma_{2j}\gamma_{2j+3})}, \qquad M^{(1)}_{j} = \sqrt{p_{xx}}\gamma_{2j}\gamma_{2j+3}\exp{(\frac{\theta_{xx}}{2}\gamma_{2j}\gamma_{2j+3})} ,}
where $r_{xx}=1-2p_{xx}$. The action of the channel on single-site Majorana operators can be obtained similarly to Eq.~\eqref{eq:sigma-xx-pos} as 
\eq{\eqsp{\Sigma_{xx}^\dagger = r_{xx} \sum_{j=1}^N & \bigg(\cos{\theta_{xx}} |j,A\sket\sbra j,A| - \sin{\theta_{xx}}|j-2,B\sket \sbra j,A| \\
&+ \sin{\theta_{xx}}|j+2,A\sket \sbra j,B| + \cos{\theta_{xx}}|j,B\sket\sbra j,B| \ \bigg).}}
The $z$ layer is the same as the model in the main text, where it couples the Majorana operators in the same unit cell (see Eq.~\eqref{eq:sigma-z-pos}). Finally, we add unitary gates given by $V_L = e^{\phi \gamma_1\gamma_{3}}$ and $V_R = e^{\phi \gamma_{2N-2}\gamma_{2N}}$ near each boundary. This completes the full Floquet period of the quantum channel evolution. For $\phi=0$, the channel obeys the chiral symmetry $\Gamma$. For non-zero values of $\phi$, boundary gates break the chiral symmetry.

In Fig.~\ref{fig:nnn-model}(b), we show the eigenvalue spectrum of the chiral symmetric model with $\phi$ set to zero. The data is shown for the topological phase with non-trivial $\nu_0$ winding number. The open boundary system exhibits two localized edge modes on both left and right edges as shown in Fig.~\ref{fig:nnn-model}(c). The edge-mode eigenvalues are real and protected by chiral symmetry. Upon adding a chiral symmetry-breaking perturbation by setting $\phi\neq 0$, these edge modes acquire an imaginary part as shown in Fig.~\ref{fig:nnn-model}(d).

In summary, we have shown an example of a chiral channel that realizes a higher integer invariant. The real eigenvalue condition for the ensuing edge modes indeed requires the chiral symmetry condition.

\section{Violation of Wick's theorem}
\label{sec:sup-wick}
In this Section, we show that the Ising quantum channel does not preserve the Gaussian nature of initial states by deriving Eq.~\eqref{eq:wick-violation} presented in the main text.

We initialize the system in a Gaussian state $\rho_0$. We denote the expectation values in this state by $\tr{(\rho_0\hat{O})}=\langle \hat{O}\rangle_0$. According to Wick's theorem \cite{bravyi2005lagrangianLinearOptics,surace2022gaussianLecNotes}, the four-point correlators evaluated in any Gaussian state can be simplified as
\eq{\label{eq:wick-definition}\langle \gamma_i\gamma_j\gamma_k\gamma_l\rangle_0 = \langle \gamma_i\gamma_j\rangle_0\langle\gamma_k\gamma_l\rangle_0 - \langle \gamma_i\gamma_k\rangle_0\langle\gamma_j\gamma_l\rangle_0 + \langle \gamma_i\gamma_l\rangle_0\langle\gamma_j\gamma_k\rangle_0. }

After one time period of the dissipative Floquet evolution, the initial state evolves to $\rho(T)=\mathcal{E}(\rho_0)$. To identify if $\rho(T)$ remains Gaussian, we check the validity of Wick's theorem in Eq.~\eqref{eq:wick-definition} with respect to $\rho(T)$ and a set of local operators defined as
\eq{\hat{O}_{mn}:=\gamma_{2m}\gamma_{2m+1}\gamma_{2n}\gamma_{2n+1}, \quad \hat{O}_m:=\gamma_{2m}\gamma_{2m+1}, \quad \hat{O}_n:=\gamma_{2n}\gamma_{2n+1} .}
A connected correlation function of these operators in the time-evolved state is given by
\eq{\label{eq:conn-corr-definition}\mathcal{C}:= \tr(\hat{O}_{mn}\mathcal{E}(\rho_0)) - \tr(\hat{O}_{m}\mathcal{E}(\rho_0)) \tr(\hat{O}_{n}\mathcal{E}(\rho_0)) .}

% Specifically, we evaluate the time-evolved connected correlation of a four-point operator $O_{mn}:=\gamma_{2m}\gamma_{2m+1}\gamma_{2n}\gamma_{2n+1}$,
% \eq{\mathcal{C} = \tr(\hat{O}_{mn}\matcal{E}(\rho_0)) -  }

To simplify the calculation, we assume that $|m-n|>2$. As a result, the operators labeled by $m$ and $n$ evolve within disjoint regions. We begin by explicitly time-evolving the operator in the Heisenberg picture to obtain 
\eq{ \hat{O}_{mn}(T) = \mathcal{E}_z^\dagger \mathcal{E}_{xx}^\dagger(\gamma_{2m}\gamma_{2m+1}\gamma_{2n}\gamma_{2n+1}) = \mathcal{E}_z^\dagger(\gamma_{2m}\gamma_{2m+1}\gamma_{2n}\gamma_{2n+1}).  }
The final equality is obtained by noting that the $\mathcal{E}^\dagger_{xx}$ channel acts as identity on nearest-neighbor operators of the form $\gamma_{2m}\gamma_{2m+1}$ (see Eq.~\eqref{eq:p-theta-two-site}). The $\mathcal{E}_z^\dagger$ layer acts via distinct gates on each of the operators. Thus, using the single-particle action in Eq.~\eqref{eq:sigma-z-pos}, we obtain 
\eq{\eqsp{\hat{O}_{mn}(T) &= r_z^4 (\cos{\theta_z}\gamma_{2m} - \sin{\theta_z}\gamma_{2m-1})(\cos{\theta_z}\gamma_{2m+1} + \sin{\theta_z}\gamma_{2m+2})\\ & \ \ \times (\cos{\theta_z}\gamma_{2n} - \sin{\theta_z}\gamma_{2n-1})(\cos{\theta_z}\gamma_{2n+1} + \sin{\theta_z}\gamma_{2n+2}).} }
To simplify this expression, we write these linear combinations as 
\eq{\label{eq:tildes} \eqsp{ \tdgamma_a &:= (\cos{\theta_z}\gamma_{2m} - \sin{\theta_z}\gamma_{2m-1}), \quad \tdgamma_b := (\cos{\theta_z}\gamma_{2m+1} + \sin{\theta_z}\gamma_{2m+2}), \\
\tdgamma_c &:=(\cos{\theta_z}\gamma_{2n} - \sin{\theta_z}\gamma_{2n-1}), \quad \tdgamma_d:=(\cos{\theta_z}\gamma_{2n+1} + \sin{\theta_z}\gamma_{2n+2}). }}
The time-evolved operator can then be rewritten in a more compact form as
\eq{\hat{O}_{mn}(T) = r_z^4\tdgamma_a\tdgamma_b\tdgamma_c\tdgamma_d.}
Similarly, the two-point correlators evolve to 
\eq{\hat{O}_m(T) = \mathcal{E}^\dagger(\gamma_{2m}\gamma_{2m+1}) = r_z^2 \tdgamma_a\tdgamma_b, \qquad \hat{O}_n(T) = \mathcal{E}^\dagger(\gamma_{2n}\gamma_{2n+1}) = r_z^2 \tdgamma_c\tdgamma_d .}
We substitute these two results into Eq.~\eqref{eq:conn-corr-definition}, and label the resulting $\mathcal{C}$ as the exact connected correlator $C^E_{mn}$ after one Floquet period given by
\eq{\label{eq:cmn-exact}\eqsp{C^E_{mn}:=\tr{(\rho_0 \hat{O}_{mn}(T))} - \tr{(\rho_0 \hat{O}_{m}(T))}\tr{(\rho_0 \hat{O}_{n}(T))} &= r_z^4\langle \tdgamma_a\tdgamma_b\tdgamma_c\tdgamma_d\rangle_0 -r_z^4\langle \tdgamma_a\tdgamma_b\rangle_0\langle\tdgamma_c\tdgamma_d\rangle_0 \\ &= r_z^4(\langle \tdgamma_a\tdgamma_d\rangle_0\langle\tdgamma_b\tdgamma_c\rangle_0 - \langle \tdgamma_a\tdgamma_c\rangle_0\langle\tdgamma_b\tdgamma_d\rangle_0):= r_z^4 g_0 .}}
Here, we used Wick's theorem in Eq~\eqref{eq:wick-definition}, which is perfectly valid for the expectation values $\langle \ldots \rangle_0$ evaluated in the initial Gaussian state. We recover the expression for the exact correlator $C^E_{mn}$, which is used to derive Eq.~\eqref{eq:wick-violation} from the main text.

Alternatively, we compute the same connected correlation function $\mathcal{C}$ defined in Eq.~\eqref{eq:conn-corr-definition} by assuming the time-evolved state $\rho(T)$ is Gaussian, and we label it as $C^W_{mn}$. Applying Wick's theorem Eq.~\eqref{eq:wick-definition}, we obtain
\eq{\eqsp{C^W_{mn} &=  \langle \gamma_{2m}\gamma_{2m+1}\gamma_{2n}\gamma_{2n+1}\rangle_T - \langle \gamma_{2m}\gamma_{2m+1}\rangle_T\langle\gamma_{2n}\gamma_{2n+1}\rangle_T \\
&=\langle\gamma_{2m}\gamma_{2m+1}\rangle_T \langle\gamma_{2n}\gamma_{2n+1}\rangle_T - \langle \gamma_{2m}\gamma_{2n}\rangle_T \langle\gamma_{2m+1}\gamma_{2n+1}\rangle_T \\
&\quad+ \langle \gamma_{2m}\gamma_{2n+1}\rangle_T\langle\gamma_{2m+1}\gamma_{2n}\rangle_T -\langle\gamma_{2m}\gamma_{2m+1}\rangle_T\langle\gamma_{2n}\gamma_{2n+1}\rangle_T\\
&= \langle \gamma_{2m}\gamma_{2n+1}\rangle_T\langle\gamma_{2m+1}\gamma_{2n}\rangle_T - \langle \gamma_{2m}\gamma_{2n}\rangle_T \langle\gamma_{2m+1}\gamma_{2n+1}\rangle_T .}}
Here we have used a shorthand notation $\langle \hat{O}\rangle_T:=\tr{(\rho(T)\hat{O})}$. Once everything has been reduced to the two-point correlations, we switch to the Heisenberg picture to evaluate this expression:
\eq{C^W_{mn} = \langle \mathcal{E}^\dagger[\gamma_{2m}\gamma_{2n+1}]\rangle_0 \langle \mathcal{E}^\dagger[\gamma_{2m+1}\gamma_{2n}]\rangle_0 - \langle\mathcal{E}^\dagger[\gamma_{2m}\gamma_{2n}]\rangle_0 \langle \mathcal{E}^\dagger[\gamma_{2m+1}\gamma_{2n+1}]\rangle_0 .}
Applying the action of the quantum channel defined in Eq.~\eqref{eq:sigma-z-pos} and~\eqref{eq:sigma-xx-pos}, we obtain 
\eq{\eqsp{C^W_{mn} = & r_z^4r_{xx}^4 \times \langle (c_{xx} \tdgamma_a + s_{xx}\tdgamma_b) (c_{xx} \tdgamma_d - s_{xx}\tdgamma_c)\rangle_0 \times \langle (c_{xx} \tdgamma_b - s_{xx}\tdgamma_a) (c_{xx} \tdgamma_c + s_{xx}\tdgamma_d)\rangle_0 \\
- &  r_z^4r_{xx}^4 \times \langle (c_{xx} \tdgamma_a + s_{xx}\tdgamma_b) (c_{xx} \tdgamma_c + s_{xx}\tdgamma_d)\rangle_0 \times \langle (c_{xx} \tdgamma_b - s_{xx}\tdgamma_a) (c_{xx} \tdgamma_d - s_{xx}\tdgamma_c)\rangle_0.}}
Here we used $\tdgamma$ operators defined in Eq.~\eqref{eq:tildes} along with $s_{xx}:=\sin{\theta_{xx}}$ and $c_{xx}:=\cos{\theta_{xx}}$ for notational brevity. We can further simplify this expression by applying the fermionic anticommutation relations to obtain 
\eq{C^W_{mn} = r_z^4r_{xx}^4 \left( \langle\tdgamma_a\tdgamma_d \rangle_0\langle\tdgamma_b\tdgamma_c \rangle_0 - \langle\tdgamma_a\tdgamma_c \rangle_0\langle\tdgamma_b\tdgamma_d \rangle_0 \right):= r_z^4 r_{xx}^4 g_0.} 
We see that this assumption fails to reproduce the exact result obtained in Eq.~\eqref{eq:cmn-exact}. The discrepancy between these two results quantifies the deviation from the Gaussianity as
\eq{C^E_{mn}-C^W_{mn} = r_z^4 (1-r_{xx}^4) g_0.}
This is the final result presented in Eq.~\eqref{eq:wick-violation} in the main text.

\section{Effective non-Hermitian Floquet Fermi-Hubbard model}
\label{sec:effective-model}
Here, we obtain the effective description of the model using the vectorization technique similar to third quantization \cite{prosen2008third}. This description maps the Majorana operators to particles in the doubled Hilbert space, which we will refer to as \emph{super}-particles. The closure of the equations of motion for $n$-point operator correlation functions manifests as a weak $U(1)$ symmetry resulting in conservation of super-fermion number. This description will also make the dissipation-induced interactions more evident.

The super-fermion Fock states are in one-to-one correspondence with the Majorana operators as 
\eq{\hat{\gamma_1}^{\alpha_1}\hat{\gamma_2}^{\alpha_2}\hat{\gamma_3}^{\alpha_3}\ldots \hat{\gamma}_{2N}^{\alpha_{2N}} \equiv |\alpha_1\alpha_2\alpha_3\ldots \alpha_{2N}\sket:=|F_{\vec{\alpha}}\sket}
where $\alpha_j\in\{0,1\}$. The creation and annihilation superoperators are defined in terms of their action on Fock states given by
\eq{\s{c}_j^\dagger|F_{\vec{\alpha}}\sket = \delta_{\alpha_j,0}|\gamma_j F_{\vec{\alpha}}\sket , \quad \text{and} \quad \s{c}_j|F_{\vec{\alpha}}\sket = \delta_{\alpha_j,1}|\gamma_j F_{\vec{\alpha}}\sket}
The notation $(\ \s{.} \ )$ represents the super-operators. $\s{c},\s{c}^\dagger$ obey canonical fermionic anti-commutation relations originating from the operator algebra of the original $\gamma$ Majorana fermions.

Since a quantum channel acts on the space of Majorana operators, it can be represented using the creation and annihilation superoperators. We begin by analyzing the action of the elementary gate defined in Eq.~\eqref{eq:p-theta-action}. In terms of the super-fermion Fock states, we obtain
\eq{\eqsp{\varepsilon^\dagger_j = &|0_j0_{j+1}\sket \sbra 0_j0_{j+1}| + |1_j1_{j+1}\sket\sbra 1_j1_{j+1}| \\
&+ (1-2p_j)\cos{\theta_j}\ \left(|1_j0_{j+1}\sket\sbra 1_j0_{j+1}| + |0_j1_{j+1}\sket\sbra 0_j1_{j+1}|\right) \\
&+ (1-2p_j)\sin{\theta_j}\ \left(|0_j1_{j+1}\sket \sbra 1_j0_{j+1}| - |1_j0_{j+1}\sket\sbra 0_j1_{j+1}|\right).  }}
To leverage the translational invariance of the model, we rewrite this as an exponential of a non-Hermitian operator
\eq{\mathcal{E}_j^\dagger=e^{-ih_j} = e^{ \log{(1-2p_j)} (|01\sket\sbra 01| + |10\sket\sbra10|) \  +\theta_j (|01\sket\sbra10| - |10\sket\sbra 01|)}.}
Here, we have suppressed the spatial indices $j,j+1$ for brevity. Rewriting this in terms of the superoperators $\s{c}, \s{c}^\dagger$ and combining all gates, we obtain the channel for the full Floquet period as $\mathcal{E}^\dagger=e^{-i\mathcal{H}_z}e^{-i\mathcal{H}_{xx}}$. The Hamiltonians for the odd and the even layer are given by
\eq{\label{eq:real-space-ham}\eqsp{\mathcal{H}_z &= \sum_{j} \left[i\log{(1-2p_z)}(\s{n}_{2j-1}+\s{n}_{2j}) - i\theta_{z}(\s{c}^\dagger_{2j-1}\s{c}_{2j} - \s{c}^\dagger_{2j}\s{c}_{2j-1}) - 2i\log{(1-2p_z)}\s{n}_{2j-1}\s{n}_{2j} \right], \text{and}\\ 
\mathcal{H}_{xx} &= \sum_{j} \left[i\log{(1-2p_{xx})}(\s{n}_{2j}+\s{n}_{2j+1}) - i\theta_{xx}(\s{c}^\dagger_{2j}\s{c}_{2j+1} - \s{c}^\dagger_{2j+1}\s{c}_{2j}) - 2i\log{(1-2p_{xx})}\s{n}_{2j}\s{n}_{2j+1} \right].}}

To summarize, the effective dynamics is governed by a Floquet non-Hermitian Fermi-Hubbard model. Let us consider a unit cell composed of sites $2j-1,2j$. The drive is decomposed into two layers. One layer (labeled $z$) describes intra-cell dynamics, and another layer (labeled $xx$) describes inter-cell dynamics. In each layer, the fermions hop in the presence of a magnetic field, chemical potential, and nearest-neighbor Hubbard interaction. The chemical potential and Hubbard interaction have imaginary strength, rendering the Hamiltonian non-Hermitian. The interactions are unique to the dissipative setting. 

The interaction between Majorana operators located on nearest-neighbor sites in this description generates the non-Gaussian correlations identified in sec.~\ref{sec:sup-wick}. If the dissipation is turned off by setting $p_{xx}=p_z=0$, the Hubbard interaction vanishes, and the dynamics is described in terms of free fermions.

%%%%%%%%%%%%%%%%%%%%%%%%%%%%%%%%%
%%%%%%%%%%%%%%%%%%%%%%%%%%%%%%%%%

\end{document}